\documentclass[iicol, epslatex,sn-mathphys-num]{sn-jnl}

\usepackage{graphicx}%
\usepackage{multirow}%
\usepackage{amsmath,amssymb,amsfonts}%
\usepackage{amsthm}%
\usepackage{mathrsfs}%
\usepackage[title]{appendix}%
\usepackage{xcolor}%
\usepackage{bm}
\usepackage[mathlines]{lineno}

\begin{document}

\title[Oblique impacts of rotating, frictional particles]{Oblique impacts of rotating, frictional particles}

\author*[1]{\fnm{Dominik} \sur{Krengel}}\email{dominik.krengel@kaiyodai.ac.jp}

\affil*[1]{\orgdiv{Department of Marine Resources and Energy}, \orgname{Tokyo University of Marine Science and Technology}, \orgaddress{\street{4-5-7,
Konan}, \city{Minato}, \postcode{108-8477}, \state{Tokyo}, \country{Japan}}}

\date{\today}

\abstract{
Pairwise particle interactions are the core of granular mechanics, but shape significantly complicates them, so most of prior work has focused on round particles. In this work, we systematically compare the rebound kinematics of a disc and a square particle under inbound rotation. We show that, for moderate rotation, the disc's post-impact kinematics barely change, although its tangential coefficient of restitution strongly diverges from the non-rotating case at steep impact angles. The square particle is primarily affected by its impact orientation and its friction coefficient, but inbound rotation can produce stronger changes at shallower impact angles for forward tilted particles. As a result, the square can rebound with any combination of deflection direction and outgoing rotation. Disc contacts are always single contact events, while the square can undergo multiple successive contact events before it separate too far to reconnect. We further compare several restitution coefficients computed from the rebound velocities and briefly discuss what particle shape implies for numerical simulations.
}


\maketitle

\section{Introduction} 
The dynamics of granular materials, regardless of particle number, are fundamentally determined by dissipative rigid-body interactions. Particle impacts have been studied for centuries  (\,\cite{Hertz1882, Tillett1954, Johnson1985, Stronge2000, Goldsmith1999}, and references therein), but a comprehensive treatment is still lacking. 

Most earlier works have focused on round particles, whose symmetry significantly simplifies systematic treatment in experiments\,\cite{Chau2002,Zou2024} and analytically\,\cite{Stronge2000,Nordmark2009,Glocker2012,Glocker2013,Lyashenko2015,Lyashenko2017,Lyashenko2026}. Their collision behaviour differs little from those of simple mass points in basic mechanics textbooks: The particle impacts, exchanges momentum, and rebounds, typically at an angle smaller than the impact angle. With the right combination of inbound rotation and impact angle, a sphere may also deflect backwards\,\cite{Cross2019}, while irregularities in surface texture can introduce scattering in the rebound kinematics due to random transfer of energies during the collision\,\cite{Bunke2026}.

However, while the majority of studies focuses on round particles, the majority of particles is decidedly not round. Shape influences the interaction more than any other parameter\,\cite{Asteriou2018,Wang2018,Leine2021,Ge2024,Cen2024}, complicates the collision\,\cite{Ji2023,Krengel2026}, and can make the outcome appear unpredictable\,\cite{Hastie2013}. Unlike round particles, non-round particles can also deflect tangentially to the impact direction\,\cite{Shi2024,Huang2026,Mazumder2026}, which further increases the scattering of the kinematic quantities after rebound.

In many fields, particle interaction is described by restitution coefficients\,\cite{Chau2002,Brilliantov2004,Poeschel2005,Brilliantov2007,Asteriou2015,Asteriou2018,Tang2021}, which relate (different) pre- and post-impact velocities and typically lie between $0$ and $1$. A formulations exist for simple spheres\,\cite{Schwager2007,Becker2008,Mueller2011}, and coefficients for more complex particle shapes have been proposed\,\cite{Stronge1994,Stronge2001,Ji2020,Dattola2021,Dattola2023,Wedel2024,Huang2026}, though only for simplified impact conditions. Numerical applications commonly use restitution coefficients to control particle interactions (e.g.\,\cite{Chau2002,Poeschel2005, Duan2023}), usually assuming a constant value. Some approaches also try to mimic complex rebound behaviour through stochastic variation of the coefficient\,\cite{Bourrier2009,Marchelli2026}.

Although particle impacts are a simple in principle, shape introduces a complex co-dependence among parameters that cannot easily be isolated\,\cite{Krengel2026,Asteriou2026}. The impact angle determines the distribution of normal and tangential impact velocities, shape alters the contact geometry, and friction couples the translational and rotational degrees of freedom. Inbound rotation further changes the tangential velocity of the contact point, and also interacts with the particle shape, orientation and friction. Because of this complexity, shape has largely been omitted from consideration. Without careful control over many initial parameters, its influence is lost in apparent ``random scattering''. 

The present extends our previous work\,\cite{Krengel2026} of particle impacts without inbound rotation, which showed how and why particle geometry affects the rebound kinematics. Here we study the combined influence of particle shape, orientation, impact angle and inbound rotation for a circular and square particle and provide a systematic mapping of the four dimensional phase space relevant for particle collisions. We further discuss the implications our findings have for simulations of non-spherical particles.

\section{DEM Simulation} 
We perform {D}iscrete {Element} simulations (DEM) of the planar impact of a square and a disc, based on a polygonal hard-particle soft-contact scheme by Matuttis and Chen\,\cite{Matuttis2014}. 
\subsection{Numerical Method} \label{ssec:method}
\begin{figure}[t]
 \centering
 \includegraphics[width=0.7\columnwidth]{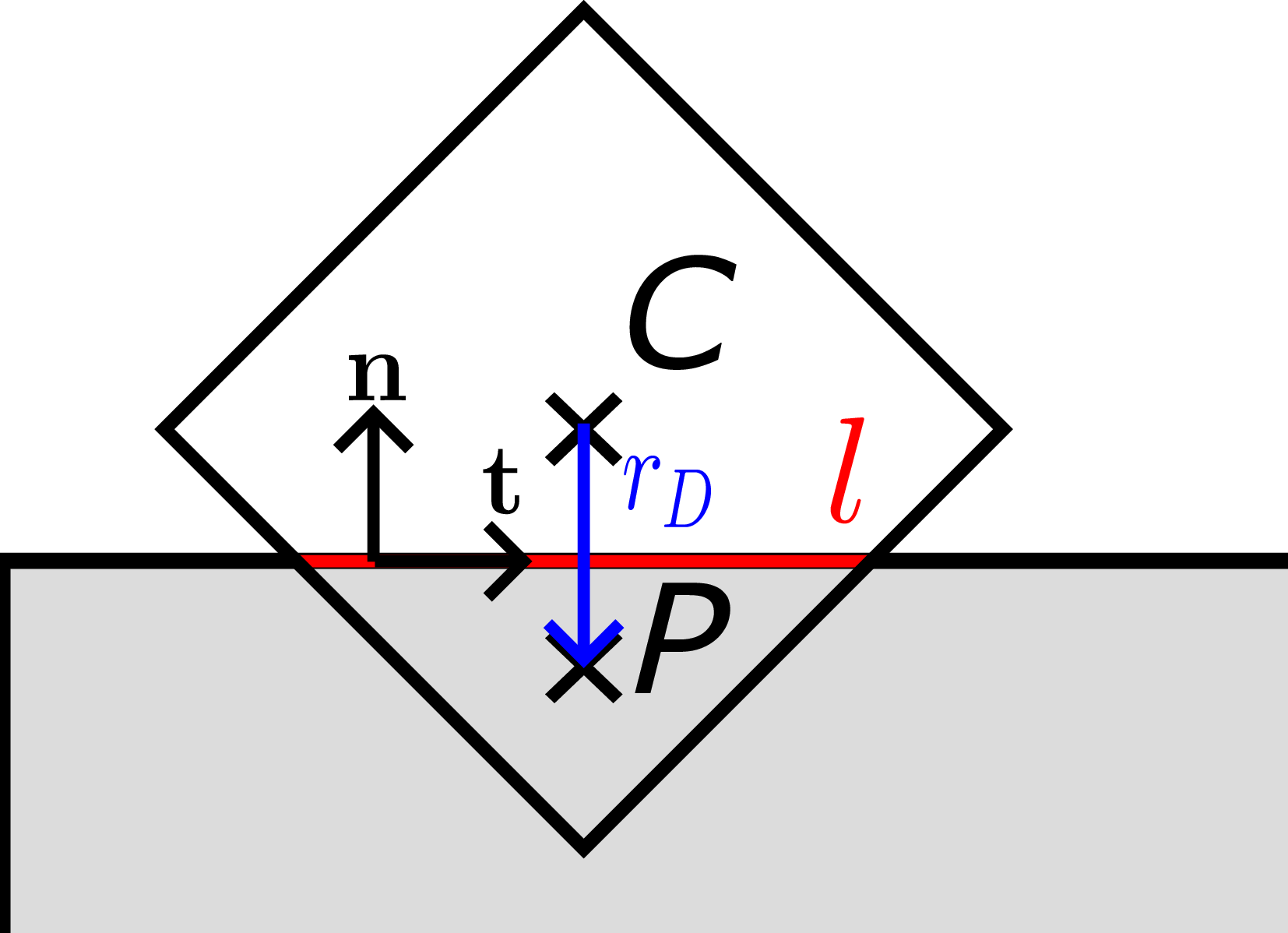}
 \caption{Contact geometry between the square and the wall, with the overlap centroid $\bm{P}$, the contact vectors $\mathbf{r}_{\mathrm{P},\mathrm{W}}$  and the contact length $l$. The contact normal and tangential directions are given by $\bm{n}$ and $\bm{t}$. The overlap is significantly exaggerated for the purpose of illustration.}
 \label{fig:DEMmethod}
\end{figure}
The interaction force between the particle and wall is based on the overlap area $A$ as a measure of the physical deformation of the particle and acts on the centroid $P$ of the overlap area. The tangential contact direction $\bm{t}$ is given by the line connecting the intersection points $S_1$ and $S_2$, which also fixes the normal direction $\bm{n}$, see Fig.\,\ref{fig:DEMmethod}. The elastic normal force is given by
\begin{equation}
 F_{\mathrm{el}} = \frac{YA}{l} ,
\end{equation}
with the Young's modulus $Y$ and a characteristic length
\begin{equation}
 l = 4\frac{|\mathbf{r}_{\mathrm{P}}||\mathbf{r}_{\mathrm{W}}|}{|\mathbf{r}_{\mathrm{P}}|+|\mathbf{r}_{\mathrm{W}}|}
\end{equation}
for the contact vectors $\mathbf{r}_{\mathrm{P},\mathrm{W}}$ between the centres of mass $\mathbf{C}$ to $\mathbf{P}$ to define the force in units of [N]. A dissipative force,
\begin{equation}
 F_{\mathrm{diss}} = \gamma\sqrt{mY}\frac{\dot{A}}{l},
\end{equation}
acts in normal direction, where 
\begin{equation}
 \frac{1}{m} = \frac{1}{m_{\mathrm{A}}} + \frac{1}{m_{\mathrm{B}}},
\end{equation}
is the reduced mass, and $\gamma$ is a damping parameter. The total normal force is then
\begin{equation}
 F_{\mathrm{N}} = F_{\mathrm{el}} + F_{\mathrm{diss}}.
\end{equation}
Friction, acting in tangential direction, is given by the Cundall-Strack model\,\cite{Cundall1979},
\begin{equation}
 F_{\mathrm{T}}(t) = \left\{\begin{array}{ll}
        F_{\mathrm{T}}(t-\mathrm{d}t)-k_{\mathrm{t}}v_{\mathrm{t}}\mathrm{d}t & |F_{\mathrm{T}}(t)|\leq \mu F_{\mathrm{N}}\\
				\mathrm{sgn}\left(F_{\mathrm{T}}(t-\mathrm{d}t)\right)\mu F_{\mathrm{N}} & |F_{\mathrm{T}}(t)| > \mu F_{\mathrm{N}}
\end{array}\right.,
\end{equation}
where $v_{\mathrm{t}}$ is the tangential velocity at the contact point and $k_{\mathrm{t}}$ the stiffness of a ``tangential spring''. Lastly, the torque is computed based on the total force 
\begin{equation}
 \mathbf{F} = F_{\mathrm{N}}\mathbf{n} + F_{\mathrm{T}}\mathbf{t}
\end{equation}
and the contact vectors as
\begin{equation}
 \bm{\tau} = \mathbf{r}\times\mathbf{F}.
\end{equation}

\subsection{Setup}
\begin{figure}[t]
 \centering
 \includegraphics[width=\columnwidth]{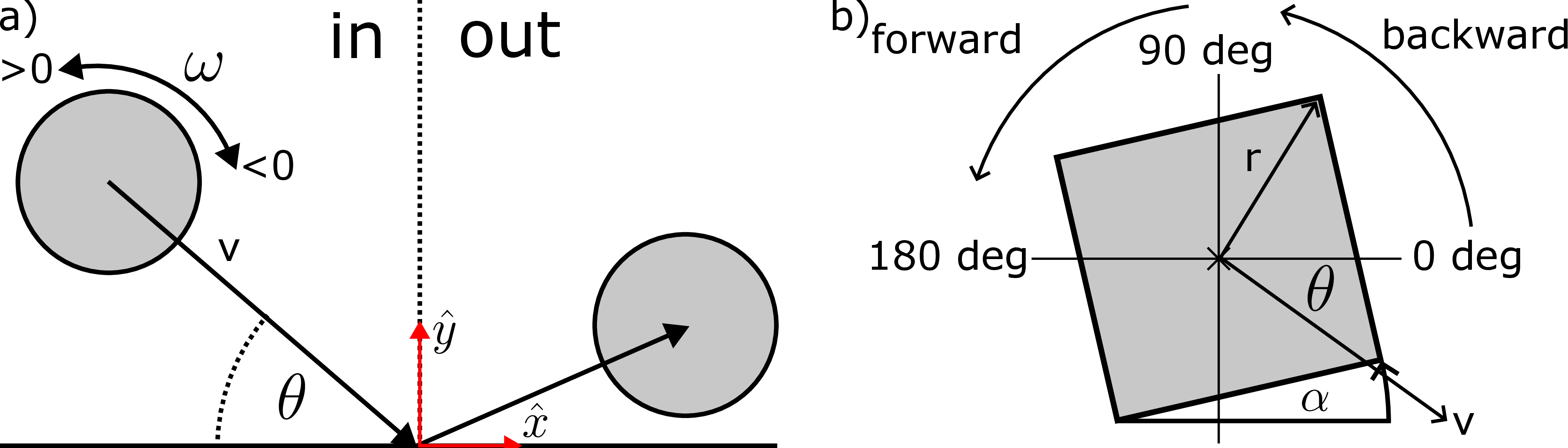}
 \caption{a) Reference frame for the impact, showing the inbound and rebound configuration. The normal direction is aligned with the $y$-coordinate, and the tangential direction with the $x$-coordinate. Impact and rebound angles are measured from the impact plane to the impact normal. \\b) The orientation $\alpha$ of the square is measured with respect to the angle between particle edge and impact plane. The particle is forward facing when the lowest vertex is behind the centre of mass, and backward facing when the vertex is in front. Forward rotation is understood as the particle turning into the direction of travel, i.e. in clockwise direction with $\omega<0^{\circ}/s$, and backward rotation as the opposite.}
 \label{fig:setup}
\end{figure}
Both the disc and the square are placed initially at a fixed distance above the plate. The disc is modelled as a high order polygon with $N_{\mathrm{C}}=120$ corners, inscribed in a circle with radius $r=0.01\sqrt{2}$\,m, the square is likewise inscribed in a circle with the same radius, so that $r$ is the distance between a vertex and the centre of mass and the edge length of the square is 2. The initial rectilinear velocity magnitude $v=0.05$\,m/s is constant for all cases so that the velocity components are given by
\begin{equation}
 \left( \begin{array}{l}v_x(0)\\v_y(0)\end{array}\right) = v\left(\begin{array}{l}\cos{\theta}\\ \sin{\theta}\end{array}\right). 
\end{equation}
This means, in contrast to many studies, only the ratio between impact normal and tangential velocity is fixed, not their individual values. For this specific study, the vertical- (y) direction is parallel to the normal direction $\bm{n}$ of the contact, the horizontal- (x) direction equivalent to the tangential direction $\bm{t}$. 
Both the particle and the plate have a finite Young's modulus, so the particle numerically penetrates the plate during contact as a stand-in for deformation, but no internal degrees of freedom (e.g. vibration) are allowed. Gravity is disabled during the simulation to remove its effect on impact trajectory and velocity. The inbound angular velocity varies, but is not allowed to affect the particle orientation until contact with the plane is initiated to maintain the prescribed initial orientation. 
The simulation algorithm does not require a restitution coefficient, but instead directly takes the material properties as parameters for the contact forces. The simulation parameters are given in Tab.\,\ref{tab:parameters}. For discs without initial rotation we investigate additional friction coefficients within the range $\mu\in[0, 1]$ and damping coefficients $\gamma$ of the normal contact force. For the square, we additionally vary the orientation of the particle before impact within their symmetry angle.
The restitution coefficients are computed based on the velocities measured after the particle separates from the plane, independent of the contact process itself. 

Figure\,\ref{fig:setup}, a) shows the geometry of the setup. Impact angles $\theta_{\mathrm{in}}$ and rebound angle $\theta_{\mathrm{out}}$ are measured from the plane to the vertical direction. Rebound larger than $90^{\circ}$ indicates backward deflection of the particle. For the square, we define the particle forward facing if its centre of mass is ahead of its lowest vertex, i.e. its initial angle is $\alpha_{\mathrm{in}}<45^{\circ}$, see Fig.\,\ref{fig:setup}, b). Likewise, backward facing is defined as the centre of mass being behind the lowest vertex, $\alpha_{\mathrm{in}}>45^{\circ}$. Forward and backward rotation then are clockwise (CW, $\omega<0^{\circ}/s$) and counter-clockwise (CW, $\omega>0^{\circ}/s$) rotation of the particle.

\begin{table}[h]
\centering
\caption{Simulation parameters used in this study.}
\begin{tabular}{l|c|c}
 Timestep & d$t$ & $5\cdot10^{-6}$ [s]\\
 Gravity  & $g$  & 0\\
 Friction & $\mu$ & [0.1,0.5, 1.0]\\
 Damping  & $\gamma$ & 0.5\\
 Young's modulus & $Y$ & $10^{9}$ [N/m]\\
 Density & $\varrho$ & 5000 [kg/m$^2$]\\
 Initial velocity & $v(0)$ & 0.05 [m/s]\\
 Initial angular velocity & $\omega_{\mathrm{in}}$ & [-50,+50] [$\circ$/s]\\
 Impact angle & $\theta_{\mathrm{in}}$ &4-89$^{\circ}$
\end{tabular}
\label{tab:parameters}
\end{table}

\section{Results}

\subsection{Post-collision kinematics}
\begin{figure}[h]
 \centering
 \includegraphics[width=\columnwidth]{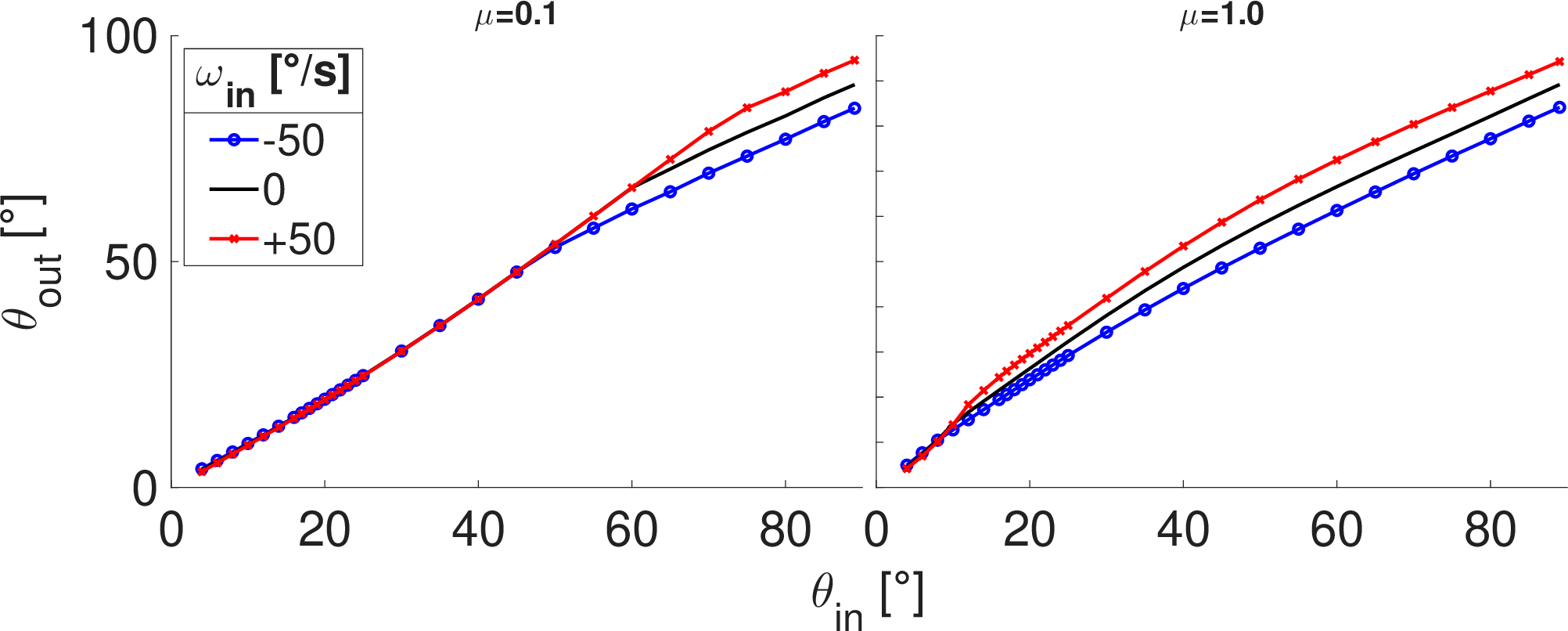}
 \caption{(Top) Rebound angle $\theta_{\mathrm{out}}$ with respect to inbound angular velocity and friction for the disc and (bottom) influence of inbound angular velocity relative to a non-rotating disc. The angular velocity varies between -50 and +50 [$\circ$/s].}
 \label{fig:N120_thetaout}
\end{figure}

When the particle impacts the plane, inbound rotation affects the velocity of the contact point leading to different rebound behaviour. 
For the disc, the influence of $\omega_{\mathrm{in}}$ on $\theta_{\mathrm{out}}$ are straightforward (Fig.\,\ref{fig:N120_thetaout}): Clockwise rotation ($\omega_{\mathrm{in}}<0$, in travel direction, CW) slightly decreases $\theta_{\mathrm{out}}$, while counter-clockwise rotation ($\omega_{\mathrm{in}}>0$, CCW) leads to an increase. The overall influence of $\omega_{\mathrm{in}}$ is small though. For $|\omega_{\mathrm{in}}|=50^{\circ}/s$ the impact angle varies by up to only $\pm 6^{\circ}$ for near perpendicular impacts compared to no inbound rotation, unaffected by the friction coefficient $\mu$. At lower impact angles $\theta_{\mathrm{in}}$ the effect of inbound rotation weakens or vanishes altogether for near parallel impacts, with $\mu$ controlling at which impact angle $\theta_{\mathrm{out}}$ begins to diverge from the non-rotating case. The divergence is further controlled by the sign of $\omega_{\mathrm{in}}$ as CW rotation deviates earlier than CCW rotation. In the case of strong CCW-rotation ($\omega_{\mathrm{in}}\geq50^{\circ}/s$) it is also possible for the disc to deflect backwards at near perpendicular impacts ($\theta_{\mathrm{in}}\geq85^{\circ}$), however the backwards deflection remains small with $\theta_{\mathrm{out}}\leq95^{\circ}$.

\begin{figure}[t]
 \centering
 \includegraphics[width=\columnwidth]{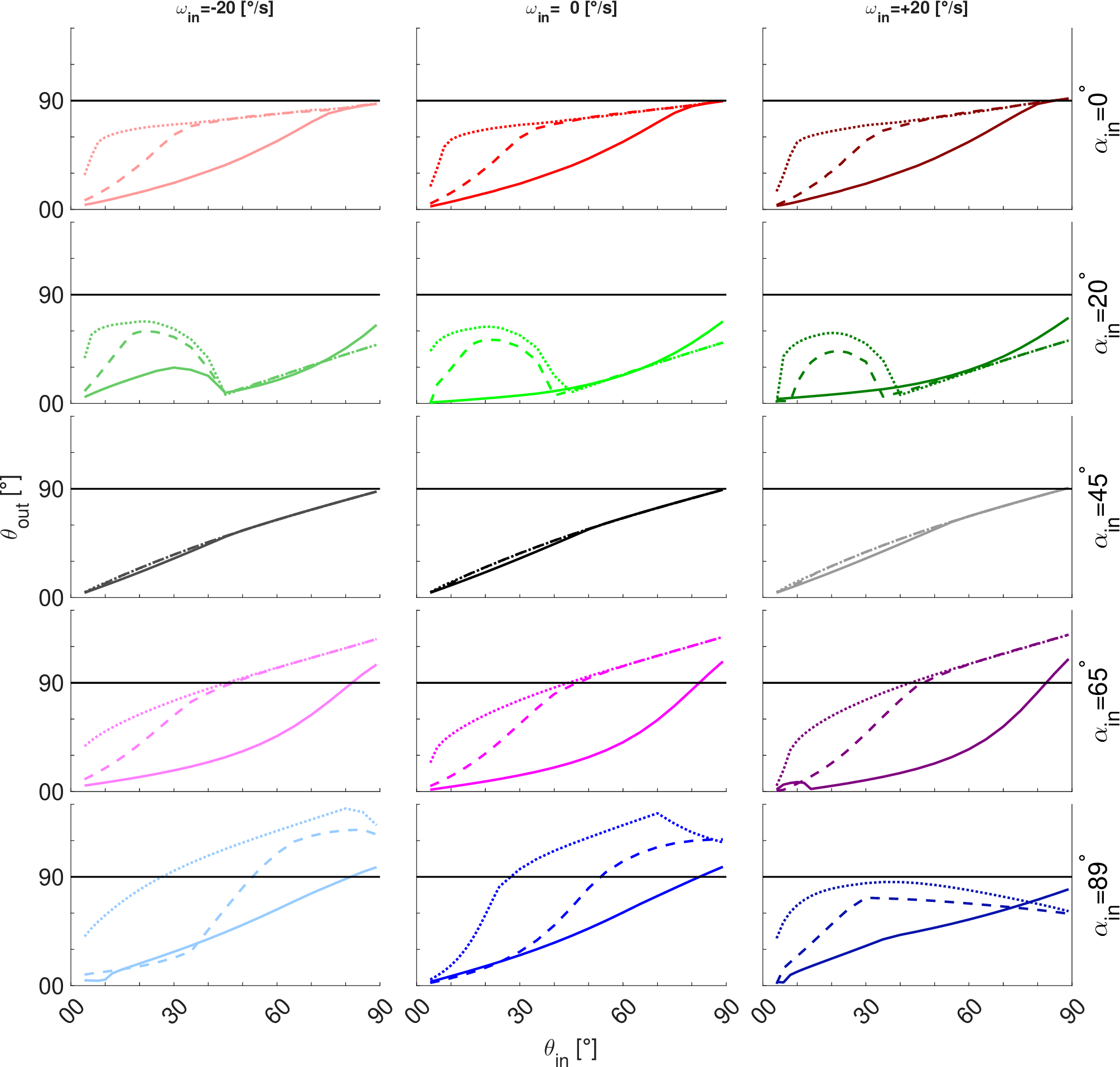}
 \caption{Rebound angle $\theta_{\mathrm{out}}$ with respect to initial angular velocity $\omega_{\mathrm{in}}$, particle orientation $\alpha_{\mathrm{in}}$ and friction $\mu$. Solid lines mark $\mu=0.1$, dashed lines $\mu=0.5$, dotted lines $\mu=1.0$. The horizontal black line demarks $\theta_{\mathrm{out}}=90^{\circ}$.}
 \label{fig:N004_thetaout}
\end{figure}

The rebound behaviour of the square is more complicated (Fig.\,\ref{fig:N004_thetaout}) as its inbound orientation $\alpha_{\mathrm{in}}$ has an additional effects on its impact mechanics. 
For $\alpha_{\mathrm{in}}=45^{\circ}$ the particle centre is vertically aligned with the contact point, which means that no additional torque is generated upon impact due to shape, and the rebound behaviour largely matches that of the disc, with minimal influence of friction. In any other instance, $\mu$ significantly alters the dependence of $\theta_{\mathrm{out}}$ on the impact angle. 

If the particle is oriented parallel or near parallel to the surface ($\alpha_{\mathrm{in}} \gtrsim 0^{\circ}$), its rebound direction is largely similar across different $\omega_{\mathrm{in}}$ :
For small $\mu\lesssim 0.1$ $\theta_{\mathrm{out}}$ increases smoothly with $\theta_{\mathrm{in}}$, with a slightly higher rate of increase at moderate to steep impact angles, $45^{\circ}\geq\theta_{\mathrm{in}}\geq80^{\circ}$. 
For large $\mu\gtrsim 1$  the rebound angle increases notably faster at low impact angles, then converges onto the rebound behaviour for small $\mu$ at $\mu$-dependent $\theta_{\mathrm{in}}$ due to the decreasing tangential velocity component .
Regardless of the value of $\mu$, without inbound rotation or clockwise rotation ($\omega_{\mathrm{in}}\leq0^{\circ}/s$) the particle always deflects forward ($\theta_{\mathrm{out}}<90^{\circ}$. However, backward deflection becomes possible for larger inbound backward rotation, $\omega_{\mathrm{in}}>20^{\circ}/s$ at steep impact angles.

The situation differs for near parallel particles with a slight backwards tilt, $\theta_{\mathrm{in}}\lesssim90^{\circ}$. Here, the rebound angle shows strong dependence on the inbound angular velocity. Backward deflection occurs for no, or CW inbound rotation, with the $\theta_{\mathrm{out}}=90^{\circ}$-crossing occurring earlier for larger $\mu$, including even at shallow impact angles. The functional dependence of $\theta_{\mathrm{out}}$ on $\theta_{\mathrm{in}}$, however, is non-monotonous for $\mu\geq0.5$ and decreases again for near-normal impacts. In contrast, if the particle is rotating counter-clockwise, no backward deflection occurs, and the maximum deflection angle may occur for shallower impact angles $\theta_{\mathrm{in}}(\mathrm{max}(\theta_{\mathrm{in}}))\sim30^{\circ}$, depending on $\mu$.

For general backwards tilt ($45^{\circ}<\alpha_{\mathrm{in}}<89^{\circ}$) $\theta_{\mathrm{out}}$ increases monotonously with $\theta_{\mathrm{in}}$ if $\omega_{\mathrm{in}}\leq0$, but shows a small local minimum at small impact angles if $\omega_{\mathrm{in}}>0^{\circ}/s$ and $\mu=0.1$. Backward rotation is possible for all $\omega_{\mathrm{in}}$, with the transition impact angle barely depending on $\omega_{\mathrm{in}}\leq0$, but being more influenced by $\mu$ instead.

For forward tilting particles (CW-orientation, $0<\alpha_{\mathrm{in}}<45^{\circ}$), the particle deflection differs notably. Regardless of inbound rotation, the rebound angle has a maximum at $\theta_{\mathrm{in}}<45^{\circ}$, followed by a sharp decrease, a minimum and then another increase. For low values of $\mu$, the initial maximum can vanish if $\omega_{\mathrm{in}}\geq0^\circ/s$, while for $\omega_{\mathrm{in}}<0^\circ/s$ it shifts towards larger values of $\theta_{\mathrm{in}}$. Depending on the specific combination of $\alpha_{\mathrm{in}}$, $\omega_{\mathrm{in}}$ and $\mu$, the initial maximum may even be larger than the rebound angle for perpendicular impacts.

\begin{figure}[t]
 \centering
 \includegraphics[width=\columnwidth]{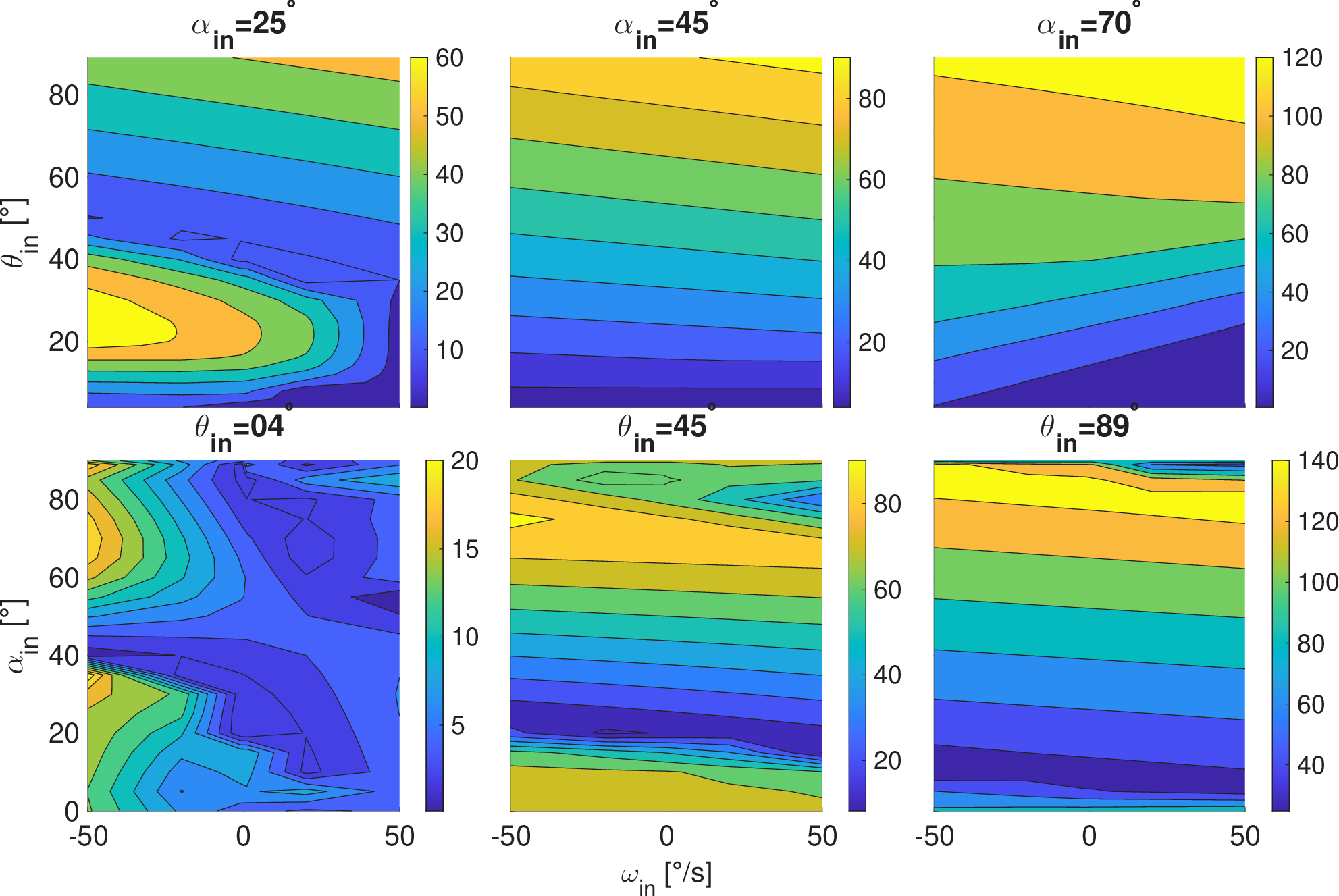}
 \caption{Functional dependence of the rebound angle $\theta_{\mathrm{out}}$ (colour) on the initial angular velocity $\omega_{\mathrm{in}}$ for selected impact angles $\theta_{\mathrm{in}}$ and impact orientations $\alpha_{\mathrm{in}}$ for $\mu=0.5$.}
 \label{fig:N004_thetaout2}
\end{figure}

Overall, the variation in $\theta_{\mathrm{out}}$ is large. For the here investigated range of $\omega_{\mathrm{in}}$, we find a variation of 116$^{\circ}$ for $\mu=0.1$ up to a variation of 156$^{\circ}$ at $\mu=1.0$, with the lower boundary being $<1^{\circ}$ in all cases. For higher values of $\omega_{\mathrm{in}}$ this range will obviously increase. Given a fixed $\alpha_{\mathrm{in}}$ or $\theta_{\mathrm{in}}$, the combined dependence of $\theta_{\mathrm{out}}$ on $\omega_{\mathrm{in}}$ and either $\theta_{\mathrm{in}}$ or $\alpha_{\mathrm{in}}$ also tends to rather complex, see Fig.\,\ref{fig:N004_thetaout2}. 
For a disc-like contact, when the particle centre and its lowest vertex are aligned at $\alpha_{\mathrm{in}}=45^{\circ}$, the combined dependence is still simple; $\theta_{\mathrm{out}}$ increases monotonously with $\theta_{\mathrm{in}}$ and weakly decreases with $\omega_{\mathrm{in}}$ at large $\theta_{\mathrm{in}}$, or remains constant at low $\theta_{\mathrm{in}}$ respectively, leading to a tilted, stripe-like pattern.
If the particle tilts further backwards ($\alpha_{\mathrm{in}}=70^{\circ}$), the influence of the impact angle weakens and the influence of $\omega_{\mathrm{in}}$ increases. The pattern is still stripe-like, but each layer is wider for negative $\omega_{\mathrm{in}}$ and more compact for positive $\omega_{\mathrm{in}}$. The overall range of possible $\theta_{\mathrm{out}}$ increases.
If the particle tilts forward in clockwise direction ($\alpha_{\mathrm{in}}=25^{\circ}$), the tilted, stripe-like pattern is the same at steeper impact angles, $\theta_{\mathrm{in}}\geq50^{\circ}$. For $\theta_{\mathrm{in}}<50^{\circ}$ a significant dependence on $\omega_{\mathrm{in}}$ emerges with a maximum deflection for maximum CCW-rotation and an impact angle of around 30$^{\circ}$.

For near perpendicular impacts ($\theta_{\mathrm{in}}\lesssim89^{\circ}$) the influence of the impact orientation is similar stratified, the rebound angle increasing with monotonously with inbound angular velocity, and decreasing slightly with increasing angular velocity. Deviations from this pattern occur for parallel or near parallel particle orientation at $\omega_{\mathrm{in}}<0$, respectively $\omega_{\mathrm{in}}>0$, depending on whether the particle is tilted backward of forward, where $\theta_{\mathrm{out}}$ rapidly increases or decreases across a short range of $\alpha_{\mathrm{in}}$.
At lower impact angles ($\theta_{\mathrm{in}}\sim45^{\circ}$) the increasing, stratified co-dependence on $\omega_{\mathrm{in}}$ and $\alpha_{\mathrm{in}}$ remains for $20\lesssim\alpha_{\mathrm{in}}\lesssim70^{\circ}$. For $\alpha_{\mathrm{in}}\leq20^{\circ}$ $\theta_{\mathrm{out}}$ rapidly increases from $\theta_{\mathrm{out}}\sim 10^{\circ}$ to $\theta_{\mathrm{out}}\sim 70^{\circ}$ within about 5$^{\circ}$ of $\alpha_{\mathrm{in}}$, and a possible maximum near, but not at $\alpha_{\mathrm{in}}=0^{\circ}$, depending on $\omega_{\mathrm{in}}$. For $\alpha_{\mathrm{in}}\geq70^{\circ}$ $\theta_{\mathrm{out}}$ decreases, with strong minima for larger CCW rotation for strongly backwards oriented particles (at $\alpha_{\mathrm{in}}\sim 75^{\circ}$ for $\omega_{\mathrm{in}}=+50^{\circ}/s$).
For shallow impacts ($\theta_{\mathrm{in}}=4^{\circ}$) the situation changes. Deflection is minimal for horizontally aligned orientations ($\alpha_{\mathrm{in}}=45^{\circ}$) at extremal angular velocities $\omega_{\mathrm{in}}\pm 50^{\circ}$, and maximal for $\alpha_{\mathrm{in}}\leq40^{\circ}$ (including a small backward tilt, $\alpha_{\mathrm{in}}\geq80^{\circ}$). From the maximum at $\alpha_{\mathrm{in}}\geq80^{\circ}$, $\theta_{\mathrm{out}}$ decreases radially with increasing $\omega_{\mathrm{in}}$ and $\omega_{\mathrm{in}}$, up to $\omega_{\mathrm{in}}\approx 0^{\circ}/s$, where $\theta_{\mathrm{out}}$ fluctuates around $\approx5^{\circ}$ for all $\omega_{\mathrm{in}}>0^{\circ}/s$. In contrast, the maximum at $\alpha_{\mathrm{in}}\leq40^{\circ}$ shows little dependence on $\alpha_{\mathrm{in}}$. For near parallel particle orientation, $80^{\circ}\leq\alpha_{\mathrm{in}}\leq 10^{\circ}$, $\theta_{\mathrm{out}}$ also becomes minimal at $0^{\circ}/s\leq\omega_{\mathrm{in}}\lesssim30^{\circ}/s$.

\begin{figure}[t]
 \centering
 \includegraphics[width=\columnwidth]{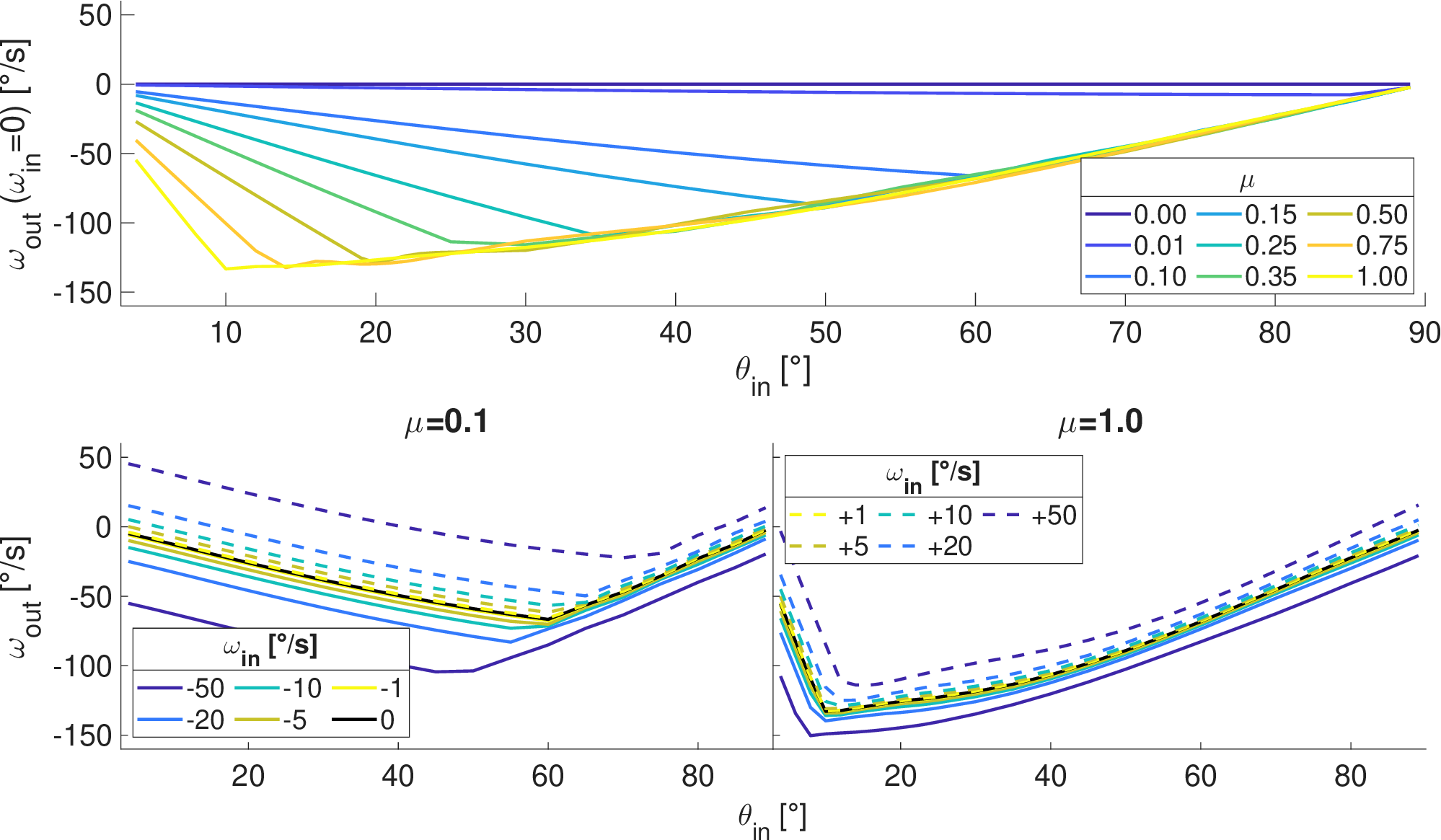}
 \caption{Rebound angular velocity $\omega_{\mathrm{out}}$ induced by the collision. The upper figure shows the scaling of $\omega_{\mathrm{out}}$ with friction $\mu$ in the case of zero inbound rotation. The bottom figures show the dependence on inbound angular velocity for selected $\mu$.}
 \label{fig:N120_omegaout}
\end{figure}
Regardless of the inbound angular velocity, if the interaction is frictional, the impact always induces rotation. 
For the disc, the induced rotation in principle always acts in clockwise direction, i.e. the particle begins to roll along the surface upon contact. As the impact becomes steeper, the induced angular velocity reaches a maximum, then declines again, with perfectly tangential and perfectly normal impacts inducing no rotation at all (Fig.\,\ref{fig:N120_omegaout}), agreeing with previous experimental\,\cite{Gorham2000} and analytical results\,\cite{Lyashenko2017}. Larger values of $\mu$ both increase the maximum value of $|\omega_{\mathrm{out}}|$ and shift its occurrence to shallower impact angles.
 The presence of inbound angular velocity shifts the $\omega_{\mathrm{out}}(\theta_{\mathrm{in}})$-curves, but does not change their underlying form. Forward rotation (CW, $\omega<0$) shifts the rebound angular velocity to lower values, with an earlier occurring minimum, backwards rotation (CCW, $\omega>0$) shifts the  $\omega_{\mathrm{out}}$ to larger values and later peaks. 
During contact the tangential contact forces induces a rotational moment that acts in CCW-direction, which decreases the inbound angular velocity. For CW rotation and lower values of $\mu$, this means that, even though the form of the curve itself remains, the maximal rebound angular velocity magnitude occurs now at either glancing or near normal impacts rather than for moderate impact angles as with CCW or no rotation. Conversely, this also means, that the disc may change its direction of rotation after the impact depending on the impact angle and the inbound angular velocity.

\begin{figure}[h]
 \centering
 \includegraphics[width=\columnwidth]{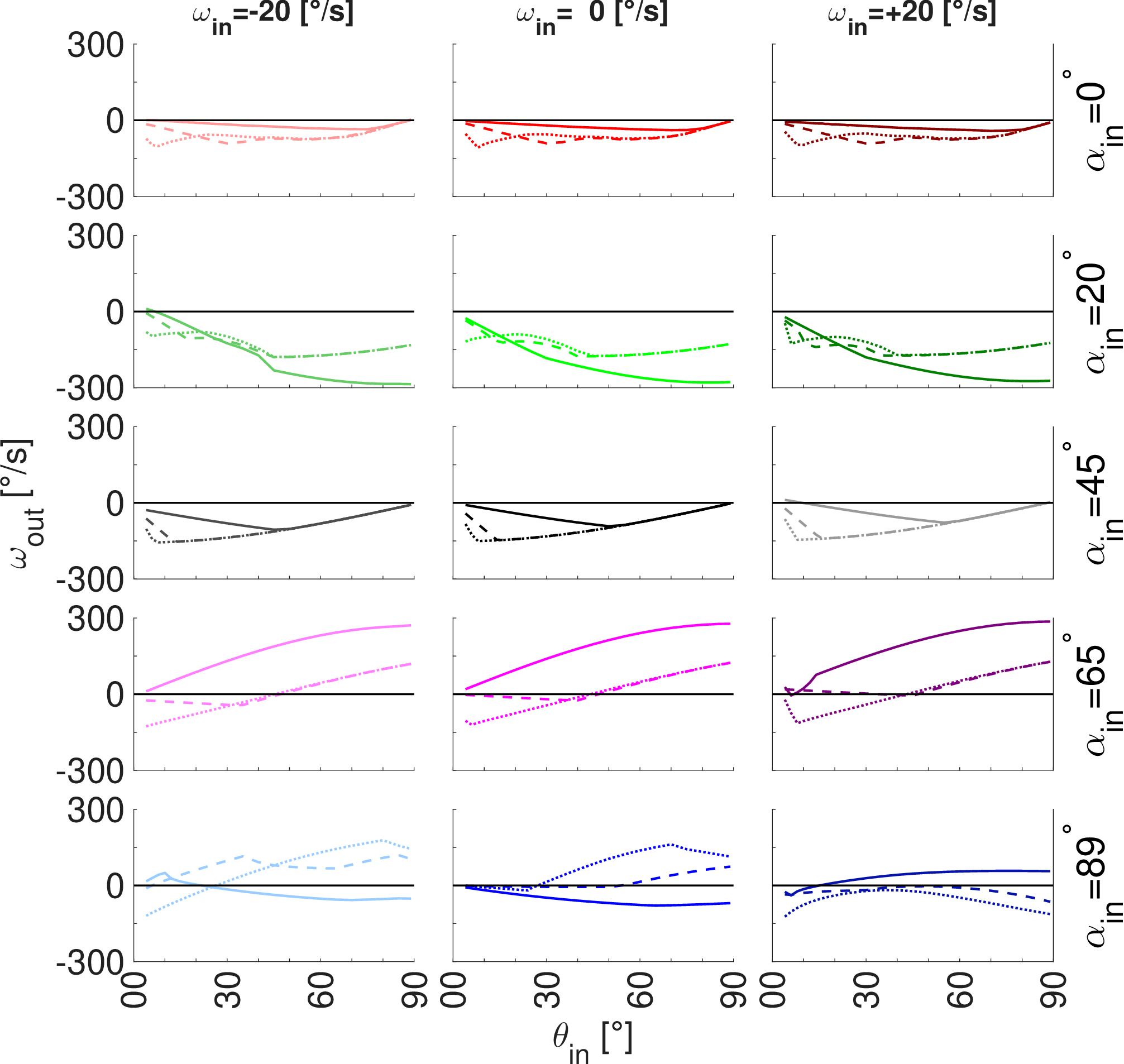}
 \caption{Rebound angular velocity $\omega_{\mathrm{out}}$ with respect to initial angular velocity, particle orientation and friction. Solid lines mark $\mu=0.1$, dashed lines $\mu=0.5$, dotted lines $\mu=1.0$.}
 \label{fig:N004_omegaout}
\end{figure}

Shape strongly couples with rotation, and so the rebound angular velocity of the disc depends additionally on the orientation of the square upon impact, see Fig.\,\ref{fig:N004_omegaout}. 
For the square at $\alpha_{\mathrm{in}}-45^{\circ}$, the rebound angular velocity largely matches the rebound of the disc, as the alignment of vertex and centre of mass in case of the square corresponds to the contact geometry of the disc and backward rotation is possible at low impact angles for CCW inbound rotation and low $\mu$. 
For parallel or near parallel orientation ($\alpha_{\mathrm{in}}\gtrsim 0^{\circ}$, the rebound rotation is largely unaffected by the presence or absence of inbound rotation and strictly negative across the range of investigated parameters. The the combined influence of impact angle and acting friction coefficient leads to a non-monotonous behaviour of $\omega_{\mathrm{out}}$ that, for $\mu\geq0.5$, can have several local extrema at different $\theta_{\mathrm{in}}$. This also means that $\omega_{\mathrm{out}}(\mu_2)<\omega_{\mathrm{out}}(\mu_3)<\omega_{\mathrm{out}}(\mu_1)$ for $\mu_1<\mu_2<\mu_3$ is possible, depending on the impact angle.
Conversely, for near parallel impact orientation with a backward tilt ($\alpha_{\mathrm{in}}\lesssim90^{\circ}$) backward rotation $\omega_{\mathrm{out}}>0$) is possible at any possible impact angle, depending on both $\mu$ and $\omega_{\mathrm{in}}$, while the dependence on the impact angle in general is non-monotonous and may exhibit both various local minima and maxima.
When the particle is tilted forward, $\omega_{\mathrm{out}}<0^{\circ}/s$ in almost all cases, with only $\mu\leq0.5$ and $\theta_{\mathrm{in}}\lesssim 20^{\circ}$ enabling small amounts of backwards rotation. Interestingly, small values of $\mu=0.1$ lead to both the largest rebound angular velocity (at low impact angles, considering the sign) and the lowest (at large impact angles) for all values of $\omega_{\mathrm{in}}$, while for $\mu\geq0.5$ the curves are independent of $\mu$ at steeper impact angles. We further find, that for $\mu\geq0.5$ $|\omega_{\mathrm{out}}|$ is non-monotonous, with secondary maxima possible at low to intermediate impact angles.
Similar behaviour occurs for backward tilted particles, however, here the rebound angular velocity is primarily positive, i.e. in CCW-direction. Backward rotation at rebound still is possible for $\theta_{\mathrm{in}}<45^{\circ}$ at $\mu\geq0.5$, regardless of $\omega_{\mathrm{in}}$, or $\theta_{\mathrm{in}}<15^{\circ}$ at $\mu=0.1$ if $\omega_{\mathrm{in}}>0$.

\begin{figure}[h]
 \centering
 \includegraphics[width=\columnwidth]{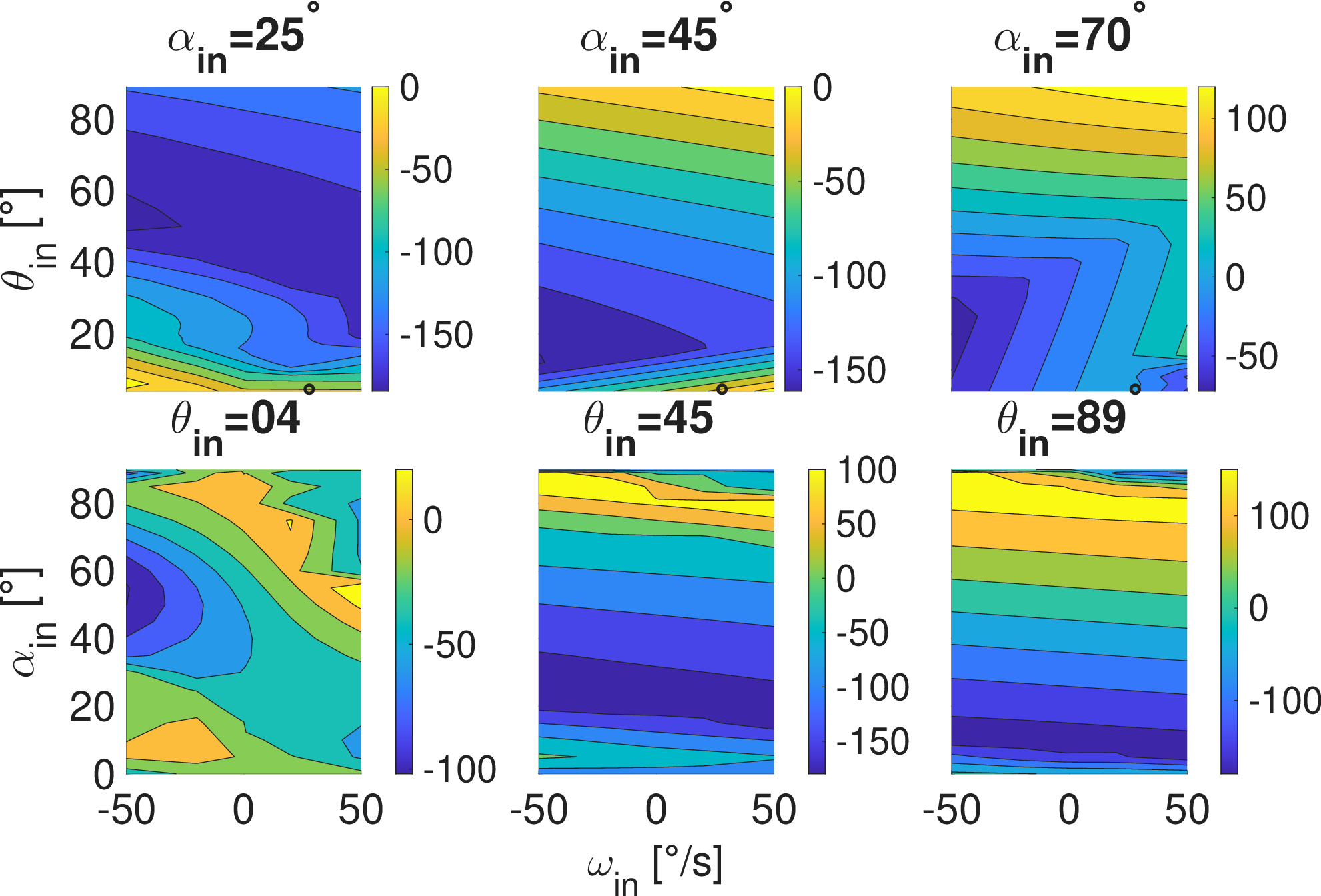}
 \caption{Functional dependence of the rebound angular velocity $\omega_{\mathrm{out}}$ (colour) on the initial angular velocity $\omega_{\mathrm{in}}$ for selected impact angles $\theta_{\mathrm{in}}$ and impact orientations $\alpha_{\mathrm{in}}$ for $\mu=0.5$.}
 \label{fig:N004_omegaout2}
\end{figure}

As with the rebound angle, the overall variation of $\omega_{\mathrm{out}}$ is large, from $-300^{\circ}/s$ to $300^{\circ}/s$, both for $\mu=0.1$. Fixing the friction coefficient and either the impact orientation $\alpha_{\mathrm{in}}$ or the impact angle $\theta_{\mathrm{in}}$ still does not simplify the dependencies (Fig.\,\ref{fig:N004_omegaout2}). For given $\alpha_{\mathrm{in}}$, $\omega_{\mathrm{out}}$ tends to show a stratified pattern with the dependence on $\omega_{\mathrm{in}}$ increasing as the particle tilts backwards. Likewise, for a given $\theta_{\mathrm{in}}$, a similar pattern appears for moderate to steep impact angles, with minima for moderate to low forward tilt, and possible maxima for small backward tilt. On the other hand, for glancing impacts, $\theta_{\mathrm{in}}=4^{\circ}$, the combined dependence on $\alpha_{\mathrm{in}}$ and $\omega_{\mathrm{in}}$ is more complicated: Two regions of large CCW induced rotation exist, at low $\alpha_{\mathrm{in}}$ and strongly negative $\omega_{\mathrm{in}}$, and at moderate to large $\alpha_{\mathrm{in}}$ for the entire range of $\omega_{\mathrm{in}}$. These regions are separated by a zone of moderate to large CW rotation. Strong CW rotation only occurs when the centre of mass is aligned with the lowest vertex ($\alpha_{\mathrm{in}}=45^{\circ}$ and large CW rotation.

\begin{figure}[h]
 \centering
 \includegraphics[width=\columnwidth]{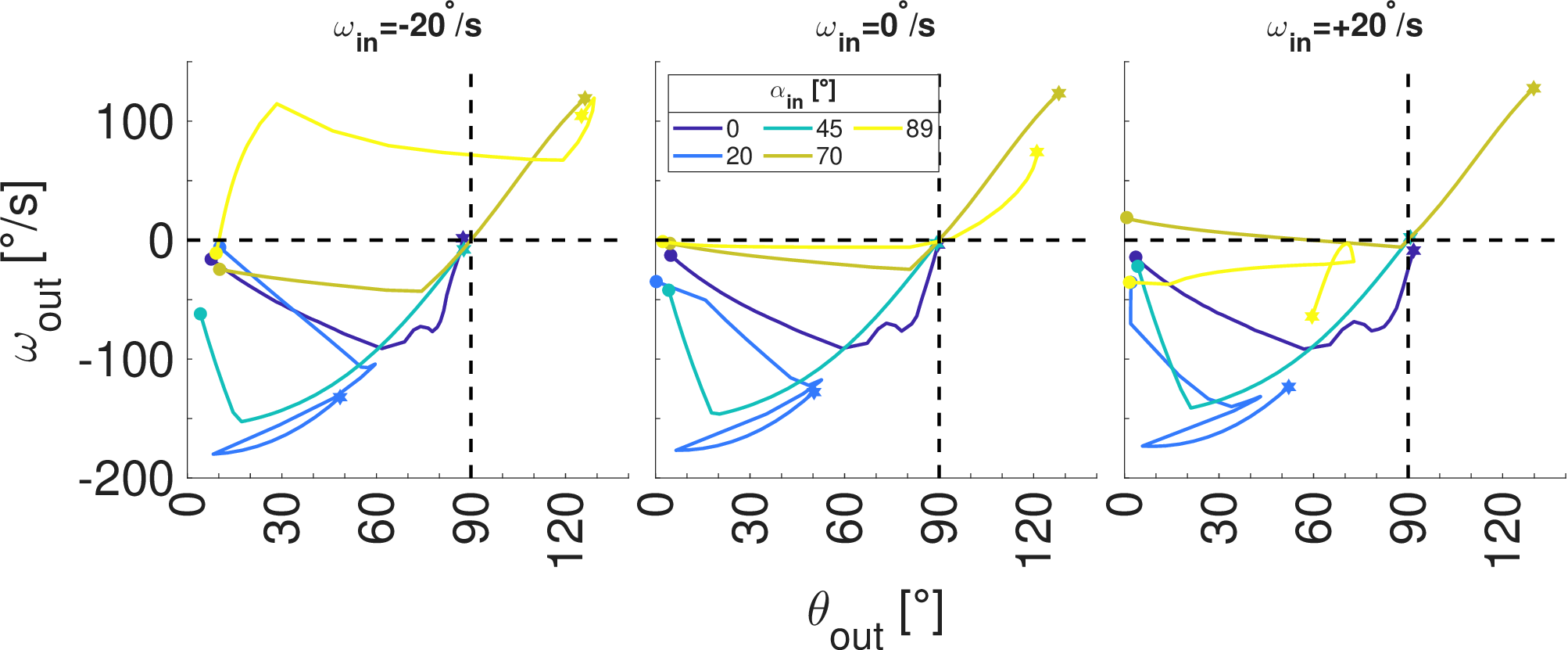}
 \caption{Correlation between rebound angle $\theta_{\mathrm{out}}$ and rebound angular velocity $\omega_{\mathrm{out}}$ for different inbound angular velocities $\omega_{\mathrm{in}}$ and particle orientations $\alpha_{\mathrm{in}}$. Each curves progresses from shallow impact angles (marked by a circle) to steep impact angles (marked by a star).}
 \label{fig:N004_thetaomega_out}
\end{figure}

Overall, the rebound angle and rebound angular velocity demonstrate a complex interplay of friction, impact angle, inbound rotation, and, in the case of non-spherical particles, inbound orientation. Prior works\,\cite{Ji2023, Krengel2024, Krengel2026} have shown the possibility of backward deflection with forward rotation, respective forward deflection with backward rotation for non-spherical particle geometries. Contrasting Fig.\,\ref{fig:N004_thetaout} and Fig.\,\ref{fig:N004_thetaout}, we see that inbound rotation widens the range of $\mu$, $\theta_{\mathrm{in}}$ and $\alpha_{\mathrm{in}}$ where this deflection behaviour can occur. Figure\,\ref{fig:N004_thetaomega_out} shows the rebound angular velocity with respect to the rebound angle. For the majority of particle orientations the collision remains in the south-eastern quadrant, forward deflection with forward rotation. However, once the centre of mass trails behind the lowest vertex, steeper impact angles lead to backward deflection with backward rotation. Inbound angular velocity then can shift these curves to forward deflection with backward rotation (generally if $\omega_{\mathrm{in}}<0$, but not necessarily so) or even permit backward deflection with forward rotation for near normal impacts and sufficiently large CCW angular velocities.

\subsection{Contact duration}\label{sec:res_contacttime}
\begin{figure}[h!]
 \centering
 \includegraphics[width=\columnwidth]{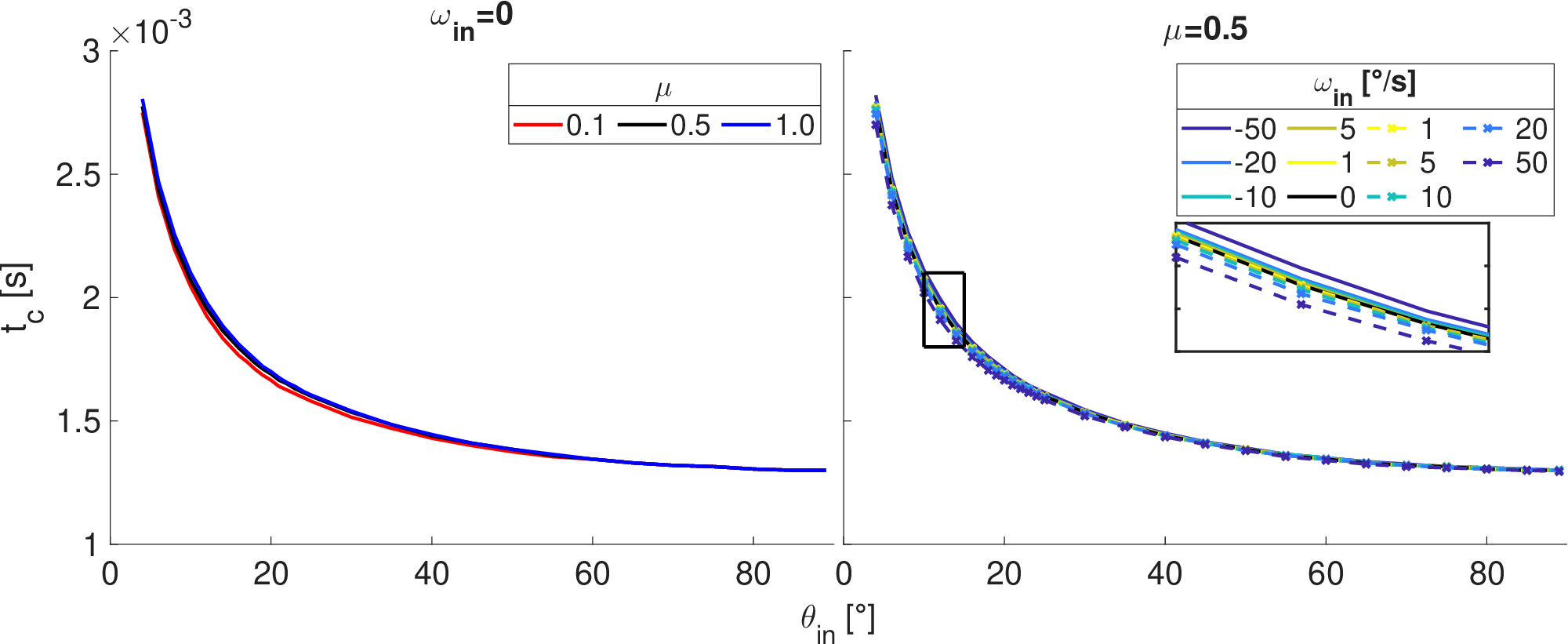}
 \caption{Duration of the contact between the disc and the wall for different initial angular velocities $\omega_{\mathrm{in}}$ and different impact angles $\theta_{\mathrm{in}}$. Equal magnitudes of $\omega_{\mathrm{in}}$ are marked in the same colour. Counter-clockwise rotation ($\omega_{\mathrm{in}}>0$) is additionally plotted with markers. The inset in the right plot shows a magnified view of the marked area, for $10^{\circ}\leq\theta_{\mathrm{in}}\leq15^{\circ}$.}
 \label{fig:N120_duration}
\end{figure}

In numerical simulations, the duration of a contact $t_{c}$ depends on the chosen contact model\,\cite{Johnson1985, KruggelEmden2007, Goldsmith2015} and may or may not depend on the normal velocity component. 
For our used force model we find that the contact duration for the disc impact increases as the impact angle becomes smaller (Fig.\,\ref{fig:N120_duration}), i.e. with decreasing normal component, by almost two for $\theta_{\mathrm{in}}=4^{\circ}$ compared to $\theta_{\mathrm{in}}=89^{\circ}$. larger friction marginally increases the contact duration for glancing impacts, increasing the duration by less than $2\%$ at $\theta_{\mathrm{in}}=4^{\circ}$. The influence of inbound rotation is likewise small. Clockwise rotation increases the contact duration, about $1.6\%$ for $\omega_{\mathrm{in}}=-50^{\circ}/s$ at $\theta_{\mathrm{in}}=4^{\circ}$, while counter-clockwise rotation decreases it, about $2.7\%$ for $\omega_{\mathrm{in}}=+50^{\circ}/s$ at $\theta_{\mathrm{in}}=4^{\circ}$.

\begin{figure}[h!]
 \centering
 \includegraphics[width=\columnwidth]{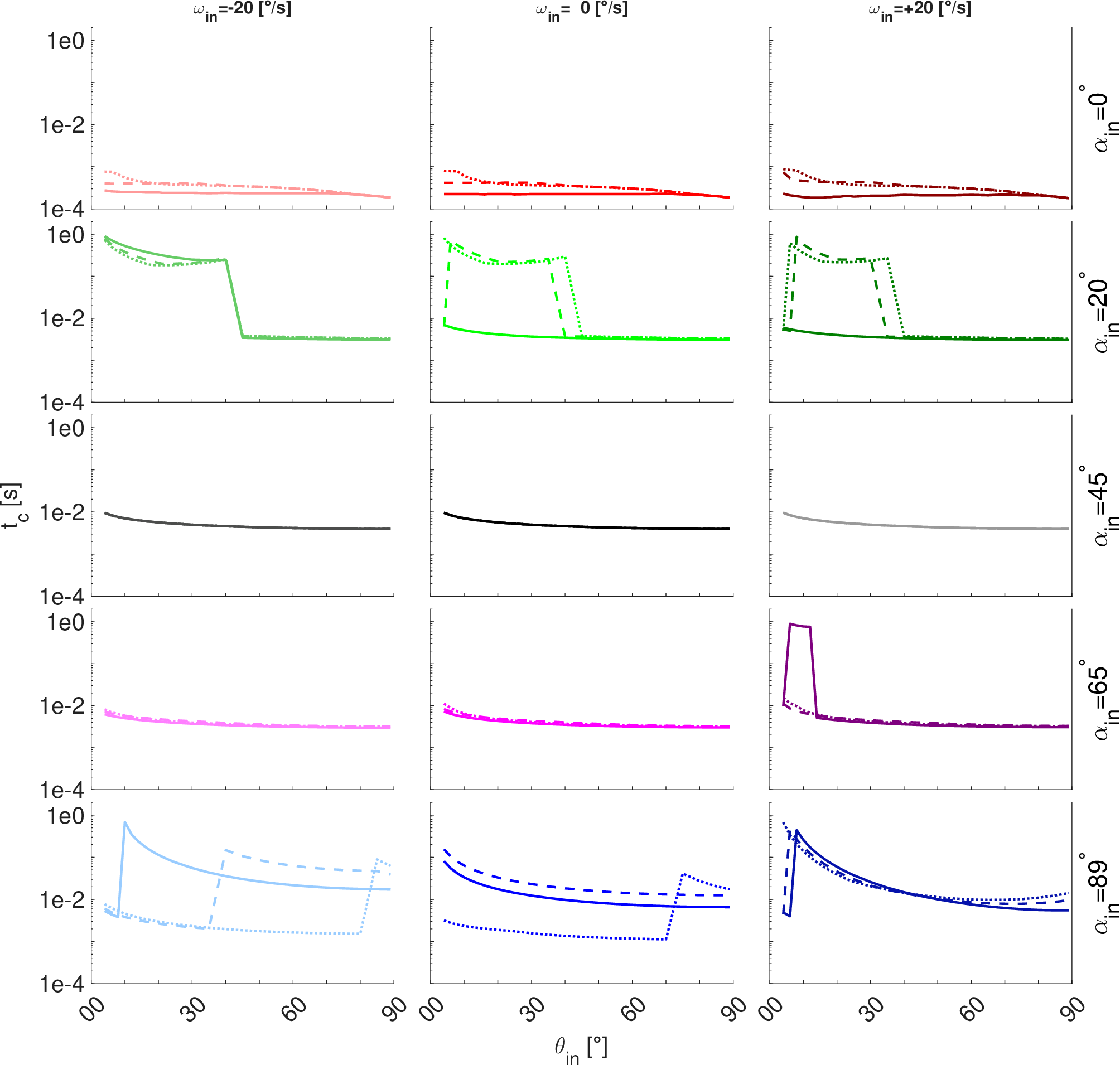}
 \caption{Duration of the contact between the square and the wall for different initial angular velocities $\omega_{\mathrm{in}}$, impact angles $\theta_{\mathrm{in}}$ and inbound orientation $\alpha_{\mathrm{in}}$. Solid lines mark $\mu=0.1$, dashed lines $\mu=0.5$, dotted lines $\mu=1.0$.}
 \label{fig:N004_duration}
\end{figure}

The square shows, once again, a more diverse picture and can vary by order of magnitudes even when varying only the impact angle, see Fig.\,\ref{fig:N004_duration}. As shown previously\,\cite{Krengel2026}, for aspherical particles a single contact event may actually be composed of two or more shorter contacts phases due to rotation of the particle. The contact time $t_{c}$ shown here is measured from contact initialisation until the end of the entire contact sequence after which the particles separate without re-contacting with the wall.
For the square impacting at $\alpha_{\mathrm{in}}=45^{\circ}$, the impact angle dependence of $t_{c}$ is the same as for the disc, but increased by a factor of about 3, ranging from 3 milliseconds to 10 ms compared to 1 to 3 ms for the disc. 
For the square impacting with an edge parallel to the ground, the contact duration ranges from 1 ms at glancing impacts with $\mu=1.0$ to 0.1 ms for normal impacts at all $\mu$. Inbound rotation changes small details of the curves but has no fundamental influences.
For minor backward tilt ($\theta_{\mathrm{in}}\lesssim89^{\circ}$), $t_{c}$ generally first decreases with increasing impact angle, then shows a sudden, steep increase by up to two orders of magnitude, then decreases again. Friction and inbound rotation at which $\theta_{\mathrm{in}}$ the initial increase occurs. At lower values if $\mu$ is low for CW rotation and at marginally higher values if $\mu$ is low for CCW rotation. For $\omega_{\mathrm{in}}\geq0$, $t_{c}$ may also be already at large values for glancing impacts, without the initial spike, or the spike possibly occurring for $\theta_{\mathrm{in}}<4^{\circ}$.
For general forward tilt ($0^{\circ}<\theta_{\mathrm{in}}<45^{\circ}$), the contact time typically is large for $\theta_{\mathrm{in}}\leq45^{\circ}$ and small with little influence of $\mu$ otherwise. In the case of absent of counter-clockwise  rotation weak friction, $\mu=0.1$, does not lead to long contact durations at any $\theta_{\mathrm{in}}$, while range of large $t_{c}$ narrows with increasing $|\omega_{\mathrm{in}}|$, with short collision durations possible for glancing impacts.
Conversely, for general backward tilt ($45^{\circ}<\theta_{\mathrm{in}}<89^{\circ}$) show little dependence on $\mu$ and $\omega_{\mathrm{in}}$, with the exception of stronger CCW rotation, for which long contacts are possible at low $\mu$ and small, but not glancing, impact angles.

\subsection{Sequences of multiple contacts}
\begin{figure}[h]
 \centering
 \includegraphics[width=\columnwidth]{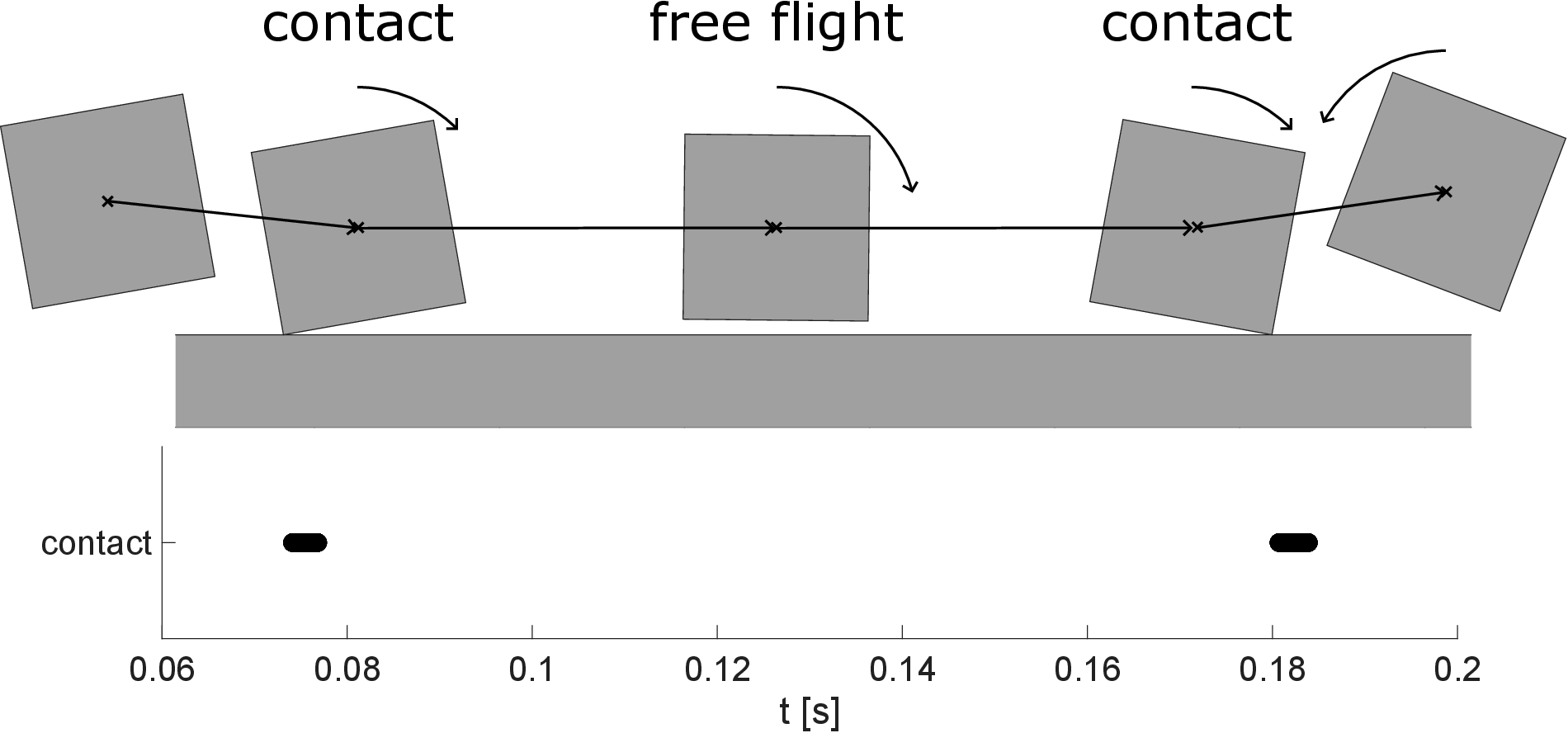}
 \caption{Example of a ``double contact'' between the square and the floor. Induced rotation during the first contact may lead to a second contact between a different vertex and the wall, leading to a different deflection behaviour.}
 \label{fig:N004_doublecontact}
\end{figure}

The long impact duration for squares shown above in Sec.\,\ref{sec:res_contacttime} is caused by a sequence of smaller impact events, in which the particle detaches after the first contact and induced (or changed during the collision) angular velocity rotates the particle fast enough so that another vertex can connect with the wall before the particle centre has moved too far away, see the sketch in Fig.\,\ref{fig:N004_doublecontact}. The separation time between subsequent collisions can range from near-instantaneous to some hundred milliseconds, depending on the specific combination of angular velocity and normal rectilinear velocity component after detachment: Slower normal velocity permits re-contacting at lower angular velocities. This condition holds for every detachment and so sequences of more than two contact events are also possible, although much less common. Typically, but not exclusively, such double-contacts are responsible for steep deflection angles at shallow impact angles or backward deflection with forward rotation.

\begin{figure}[h]
 \centering
 \includegraphics[width=\columnwidth]{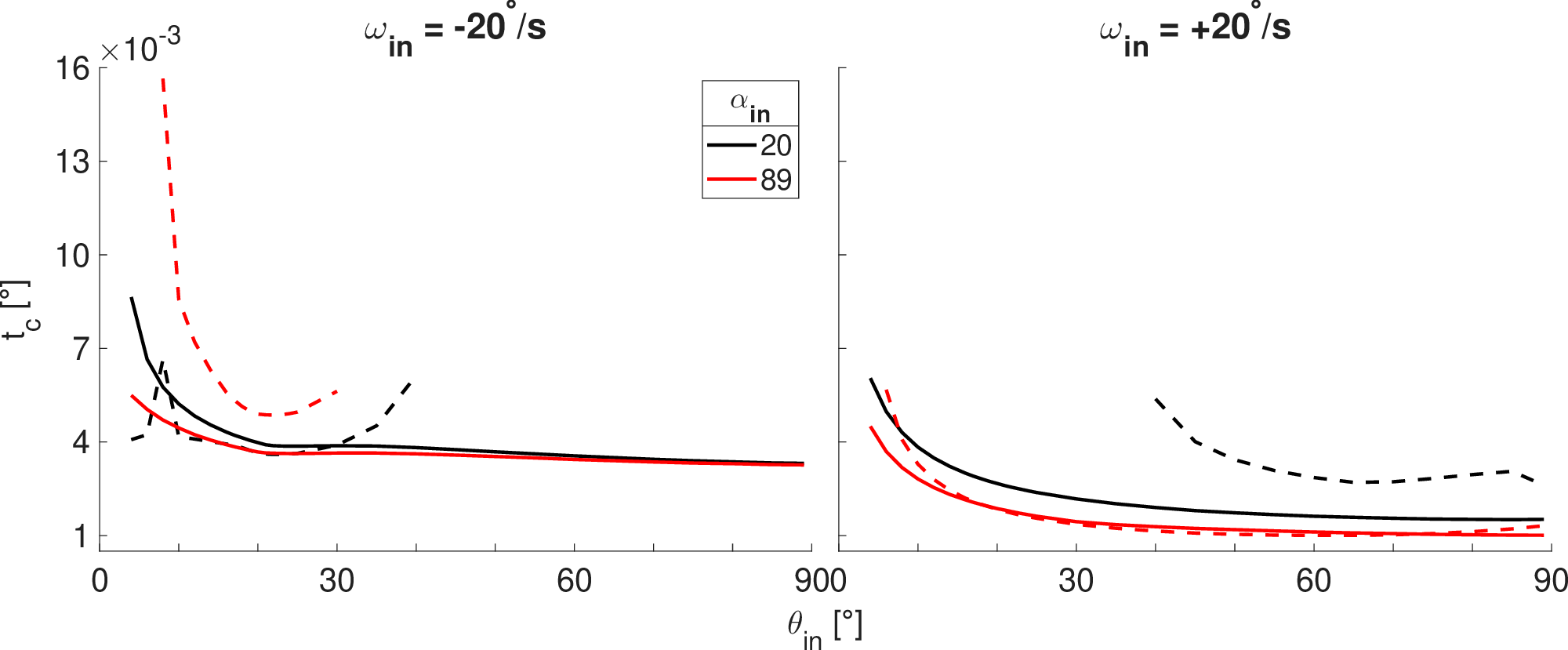}
 \caption{Split of the total contact time from Fig.\,\ref{fig:N004_duration} into their individual sub-events for $\omega_{\mathrm{in}} = \pm 20^{\circ}/s$ and $\alpha_{\mathrm{in}}=20^{\circ}$ and $89^{\circ}$. Solid lines mark the first impact event, dashed lines the second event.}
 \label{fig:N004_doublecontact_time}
\end{figure}
When we decompose such double contacts into their individual sub-events, then the contact time $t_{c,1}$ of the first event follows the same $\theta_{\mathrm{in}}$-dependence as the disc, or the square with $\alpha_{\mathrm{in}}=45^{\circ}$, and a duration ranging somewhere in-between as those. The second impact event however often takes much longer than the first, regardless if the initial impact is glancing or near normal and shows a non-monotonous dependence on $\theta_{\mathrm{in}}$, increasing again in length as the impact angle grows steep.

\begin{figure*}[t!]
 \centering
 \includegraphics[width = \textwidth]{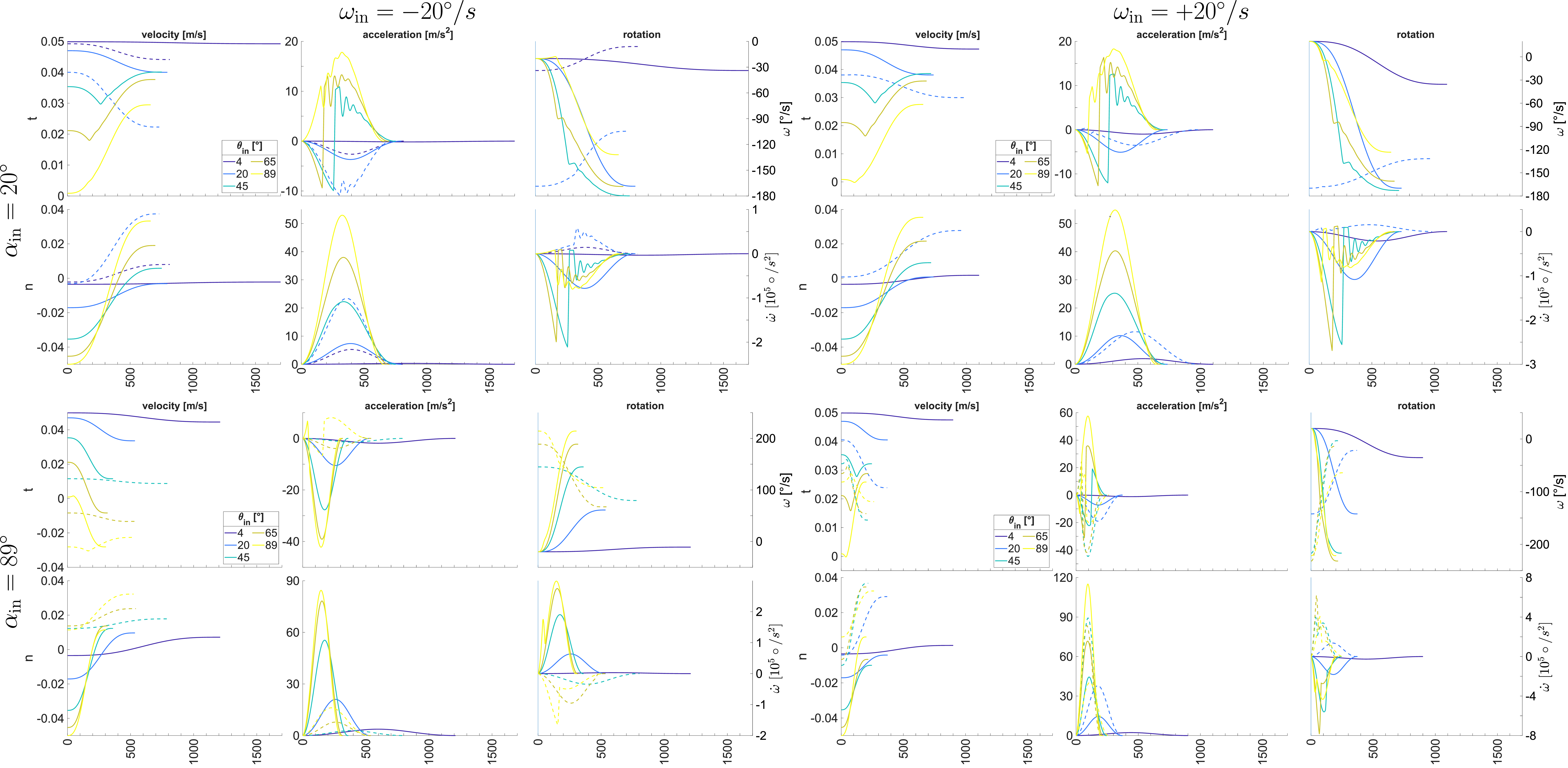}
 \caption{Evolution of kinematic quantities during the contact process for two selected initial orientations $\alpha_{\mathrm{in}}$ and inbound angular velocities $\omega_{\mathrm{in}}$. Rectilinear centre-of-mass velocity and acceleration are separated into tangential $t$ and normal $n$ components. Solid lines show the evolution during first contact, dashed lines during the second contact where applicable. The horizontal axis is constant for each subplot, the vertical axis can change depending on $\omega_{\mathrm{in}}$ and $\alpha_{\mathrm{in}}$ even for the same quantity. The horizontal axis of each subfigure is given in units of timestep $\Delta t = 5\cdot10^{-6}$ [s].}
 \label{fig:N004_doublecont_evo}
\end{figure*}

In Fig.\,\ref{fig:N004_doublecont_evo} we show the evolution of the rectilinear velocity, separated into normal ($n$) and tangential ($t$) components, the acceleration, and the angular velocity $\omega$ and angular acceleration $\dot{\omega}$ for two selected inbound angular velocities and initial particle orientations, and for several impact angles.

The principal observation here is that a contact can terminate while the centre-of-mass is still moving downward as e.g. the normal velocity curve for $(\alpha_{\mathrm{in}}=20^{\circ}, \omega_{\mathrm{in}}=-20^{\circ}/s$) and $\theta_{\mathrm{in}}=4^{\circ}$ shows. This behaviour necessitates the particle to either have small forward tilt and clockwise inbound angular velocity or stronger backward tilt with counter-clockwise rotation, so that the induced rotation from the contact is enough to move the impacting corner away from the plate before the reversal of the normal translation velocity is complete. If the impact angle is too steep, the induced rotation will be too small, although higher inbound rotation can partially enable this behaviour also at higher impact angles. Likewise, if the initial particle tilt is too large, again the induced rotation will not be enough to move the vertex sufficiently far. If the impact angle is sufficiently small, then this type of rebound will also extend the contact duration as the particle does not simply bounce of the surface but partially roll along until it detaches. More commonly, however, the particle in either contact phase rebounds normally and moves upwards once the contact ends, although the rebound normal velocity can be near zero.   

The second observation we make is that the evolution of the tangential force, and with it of the torque, can be non-smooth, regardless of the impact conditions, and even if the normal force evolves smoothly. Rather, the force fluctuates as the contact progresses and partially shows shows brief and strong changes. Depending on the impact angle and impact orientation these fluctuations either remain strictly positive, strictly negative or may vary around 0 in a sort of stick-slip oscillations around the contact point, see also\,\cite{Krengel2026} for a more detailed explanation. This leads to tangential velocities that initially decrease but then decrease again, i.e. a non-spherical particle can accelerate in tangential direction during the contact, in particular for steeper impact angles.

Subsequent contact events barely differ from first contacts, other than in their specific impact conditions, although we have observed no incidence where a following contact terminated with a negative normal velocity. Nevertheless, one difference of note is that during following impacts the angular acceleration acts in the direction opposite to the preceding contacts angular acceleration.

\subsection{Restitution coefficients}\label{sec:res_restitution}
Particle interactions are often described in terms of restitution coefficients, that is the ratio between post- ($\Delta v'$) and pre-impact velocities ($\Delta v$). Multiple coefficients exist (see e.g.\,\cite{Asteriou2018}), involving different degrees of freedom. The normal coefficient of restitution,
\begin{equation}
 e_{\mathrm{N}}=-\frac{v_{\mathrm{N}}'}{v_{\mathrm{N}}},
\end{equation}
and the tangential coefficient of restitution,
\begin{equation}
 e_{\mathrm{T}}=\frac{v_{\mathrm{T}}'}{v_{\mathrm{T}}},
\end{equation}
are the most commonly used, both to describe particle impacts and to control the rectilinear velocities of particles in numerical simulations. The kinematic coefficient of restitution,
\begin{equation}
 e_{\mathrm{kin}}=\frac{v'}{v},
 \label{eq:ekin}
\end{equation}
relates the total rectilinear post- and pre-impact velocities, $v=\sqrt{v_{\mathrm{N}}^2+v_{\mathrm{T}}^2}$, while the energy coefficient of restitution describes changes in the kinematic energy of the particles, 
\begin{equation}
 e_{\mathrm{En}}=\frac{m(v')^{2}+I(\omega')^{2}}{m(v)^{2}+I(\omega)^{2}},
\end{equation}
with the particle mass $m$ and moment of inertia $I$ and its angular velocity $\omega$. Both, $e_{\mathrm{kin}}$ and $e_{\mathrm{En}}$, are more frequently used to describe the motion of single rock fragments in rockfall events compared to the broader utilization of $e_{\mathrm{N}}$ and $e_{\mathrm{T}}$

\subsubsection{Impact of an initially non-rotating disc}
\begin{figure}[t!]
 \centering
 \includegraphics[width=\columnwidth]{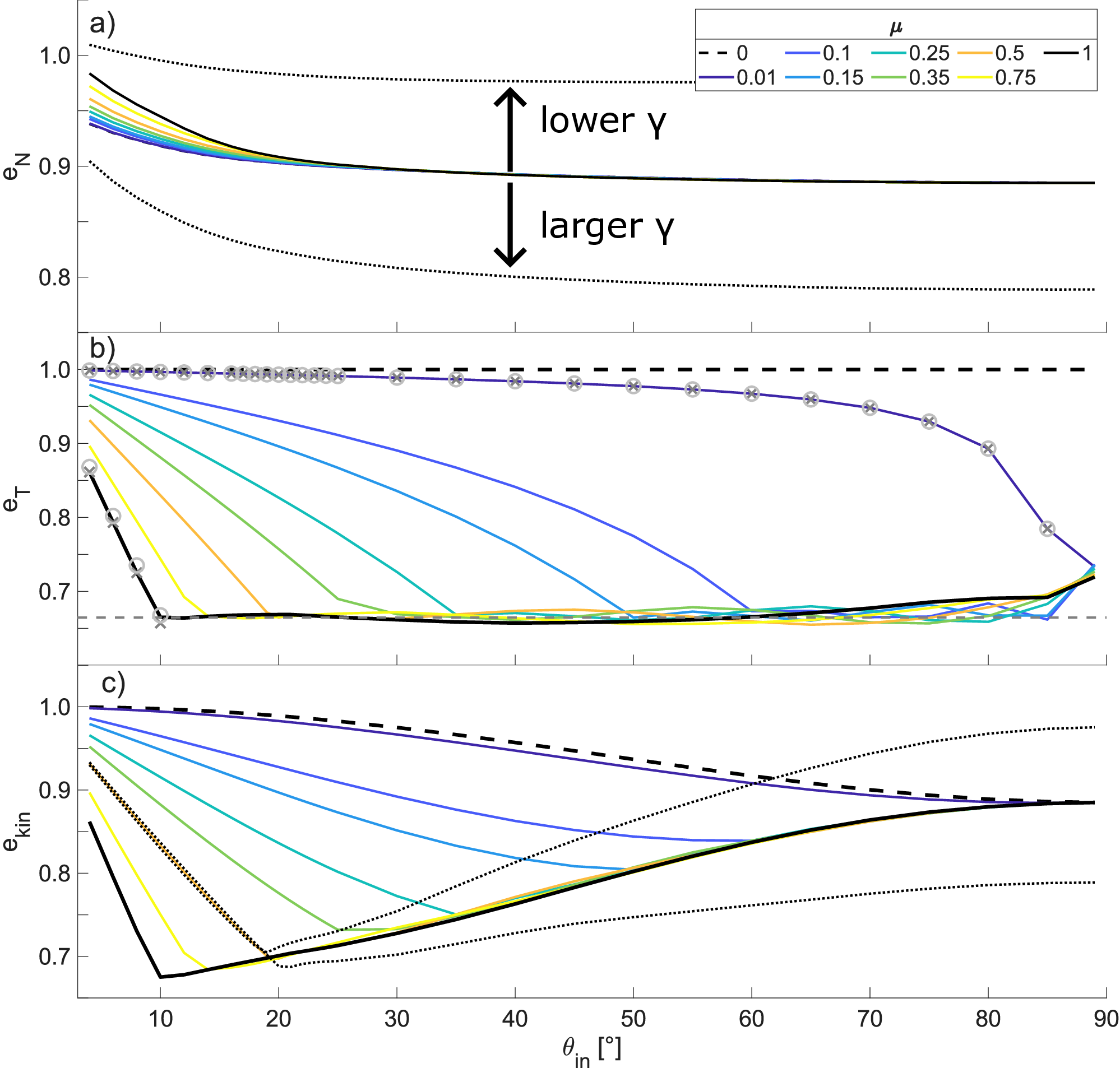}
 \caption{a) Normal $e_{\mathrm{N}}$, b) tangential $e_{\mathrm{T}}$ and c) kinematic $e_{\mathrm{kin}}$ restitution coefficients for $\omega_{\mathrm{in}}=0$ and $\gamma = 0.5$. The dotted lines in a) and c) represent $\gamma=0.1$ and $\gamma=1$ for $\mu=0.5$. The x-markers in b) are analytically computed $e_{\mathrm{T}}$, based on Eq.\,\ref{eq:eT_derivation}, using $e_{\mathrm{N}}(\theta_{\mathrm{in}})$ from a), the circular markers use a constant $e_{\mathrm{N}}(\theta_{\mathrm{in}}=90^{\circ})$.}
 \label{fig:N120_eNTK}
\end{figure}

Figure\,\ref{fig:N120_eNTK} shows the evolution of the different restitution coefficients with impact angle for the disc with $\omega_{\mathrm{in}}=0$. 
The normal restitution coefficient $e_{\mathrm{N}}$ decreases slightly for steeper impact angles due to the increase in normal contact velocity\,\cite{Tillett1954}, and is independent of $\mu$ for $\theta_{\mathrm{in}}\gtrsim 30^{\circ}$. For small to glancing impact angles instead $e_{\mathrm{T}}$ increases slightly with $\mu$, although the influence is small, for $\theta_{\mathrm{in}}=4^{\circ}$, the difference between $e_{\mathrm{N}}(\mu=0.0)$ and $e_{\mathrm{N}}(\mu=1.0)$ is less than 5\%. The impact angle at which $\mu$ begins to exert influence on $e_{\mathrm{T}}$ appears to be independent of $\mu$ and uncorrelated with the onset of the rolling regime discussed below, occurring at roughly $\theta_{\mathrm{in}}=25^{\circ}$ in all cases. Increasing or decreasing the parameter for dissipation in the normal direction, $\gamma$, shifts the curve upward for lower $\gamma$ or downward for larger $\gamma$, i.e. for weaker or stronger contact dissipation, but leaves the overall dependence on $\theta$ intact, but leads to a slightly stronger influence of the impact angle for glancing impacts.

The tangential restitution coefficient $e_{\mathrm{T}}$ shows no dependence on the damping coefficient $\gamma$, but is instead controlled by the coefficient of sliding friction, $\mu$.  It is bounded by the case of pure sliding ($\mu=0$) and pure rolling ($\mu=\infty$)\,\cite{Stronge2000}. For $\theta\rightarrow0$, all $e_{\mathrm{T}}(\mu)$ converge to the same value of $e_{\mathrm{T}} = 1$, but cannot reach it since it requires $F_{\mathrm{N}} = 0$ for $\theta=0^{\circ}$ and therefore also $F_{\mathrm{T}} = \mu F_{\mathrm{N}} =0$, i.e. a contact without normal interaction. At a critical angle $\theta\geq\theta_{\mathrm{c}}$ all $e_{\mathrm{T}}$ lead to the case for pure rolling as (ideally) all available translational tangential energy is converted into rotational motion, see also the experiment in\,\cite{Cross2019}. This collapse occurs earlier if $\mu$ is larger due to a faster rate of conversion. Practically, $e_{\mathrm{T}}$ for contacts with $\theta_{\mathrm{in}}\geq\theta_{\mathrm{C}}$ slightly oscillates around a fixed value of $\sim0.66$. These oscillations in $e_{\mathrm{T}}$ can lead to variations of approximately $2\%$ around the base value for pure rolling (or possibly even larger, depending on other material properties). 
These oscillations occur for both perfect discs and polygons with high corner numbers, so they are also insensitive to surface roughness. Rather, surface roughness adds additional noise onto these oscillations, which shifts the values of $\theta$ at which the oscillations peak. Instead they result from a competition between rolling and sliding at the finite-sized contact interface, where pure rolling is interrupted by micro-slip events\,\cite{Johnson1985}, see also\,\cite[Figs.\,9 and 11]{Krengel2026}. Their frequency also appears to increase with increasing angular distance to the onset of the rolling regime.
For near-perpendicular impacts $e_{\mathrm{T}}$ appears to slightly increase again, as the initial tangential velocity component becomes increasingly smaller and induced rotation can feed back into the tangential velocity during the contact process itself.
Until the beginning of the rolling regime, i.e. for $\theta_{\mathrm{in}}\leq\theta_{\mathrm{C}}$, $e_{\mathrm{T}}$ is well described by\,\cite{Sondergaard1990}
\begin{equation}
 e_{\mathrm{T}} = 1-\mu(1+e_{\mathrm{N}})\mathrm{tan}(\theta).
 \label{eq:eT_derivation}
\end{equation}
The approximation is shown in Fig.\,\ref{fig:N120_eNTK}, b) using $e_{\mathrm{N}}(\theta_{\mathrm{in}})$ from Fig.\,\ref{fig:N120_eNTK}, a) with x-symbols, and using a constant $e_{\mathrm{N}}$ with circular markers. For small $\mu$ both versions, the $\theta$-dependent and the fixed $e_{\mathrm{N}}$, work well, for larger $\mu$ the fixed-value $e_{\mathrm{N}}$ approach tends to overestimate $e_{\mathrm{T}}$. Both approaches deviate strongly from the measured $e_{\mathrm{T}}$ in the rolling regime, for  $\theta_{\mathrm{in}}>\theta_{\mathrm{C}}$, as Eq.\,\ref{eq:eT_derivation} quickly decreases with larger $\theta_{\mathrm{in}}$. For the rolling regime no functional relation exists for $e_{\mathrm{T}}$ and $\theta_{\mathrm{in}}$.

The kinematic restitution coefficient $e_{\mathrm{kin}}$ has a more complex dependence on $\theta$. For very small $\mu$ (i.e. negligible rolling), it decreases monotonically from $e_{\mathrm{kin}}=1$ to a $\gamma$-dependent fixed value at normal impacts. As $\mu$ increases, $e_{\mathrm{kin}}$ decreases up to a minimum, then increases again, to the $\gamma$-dependent fixed value at high $\theta$, i.e. the functional dependence becomes non-monotonous. As with $e_{\mathrm{T}}$, $e_{\mathrm{kin}}$ is bounded by the cases of pure sliding and pure rolling, upon which all curves for $\mu\gtrsim0.1$ collapse, see also the dependence of the rebound angular velocity on the impact angle shown previously in Fig.\,\ref{fig:N120_omegaout}. The normal dissipation $\gamma$ does not affect the initial decrease of $e_{\mathrm{kin}}$ at low $\theta$, but shifts its rate of increase in the rolling regime and the final convergence value at normal impacts. Like with $e_{\mathrm{T}}$, in the rolling regime, oscillations due to micro-slip  at the contact point appear. However, since the tangential velocity component in Eq.\,\ref{eq:ekin} is squared, the relative contribution of any $v_{\mathrm{T}}$ fluctuation to $e_{\mathrm{kin}}$ are small, and so the oscillations disappear quickly after $\theta_{\mathrm{c}}$.

\begin{figure}[t]
 \centering
 \includegraphics[width=\columnwidth]{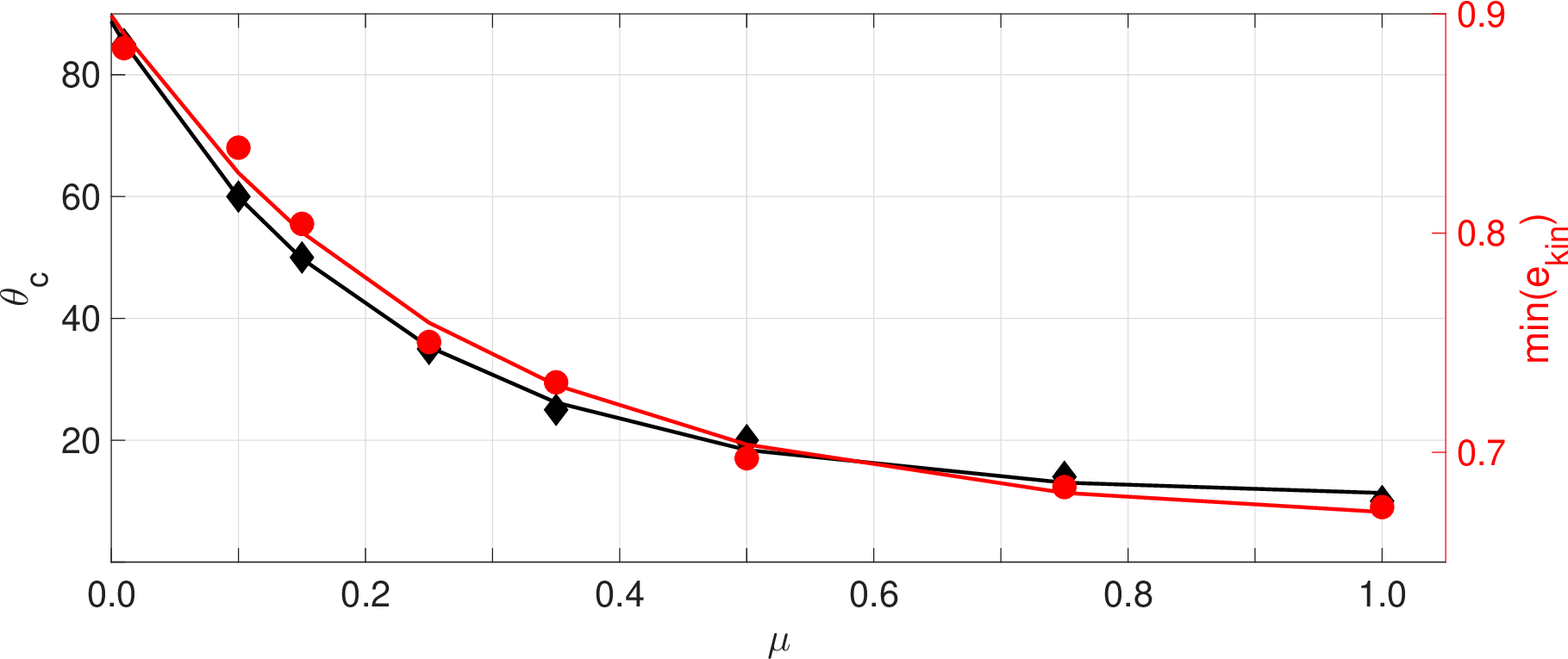}
 \caption{Value of the critical angle $\theta_c$ (left axis) and corresponding value (right axis) of the minimum kinematic restitution coefficient for the disc. The markers are simulation values, the straight lines exponential fits to the data points, omitting $\mu=0.0$.}
 \label{fig:N120_mineKin}
\end{figure}

We also note that the minima in $e_{\mathrm{kin}}$ occur at the same critical angle $\theta_{\mathrm{C}}$ as the minima for $\omega_{\mathrm{out}}$ (cf. Fig.\,\ref{fig:N120_omegaout}) and the onset of rolling in $e_{\mathrm{T}}$. Figure\,\ref{fig:N120_mineKin} shows the dependence of $\theta_{\mathrm{C}}$ and the corresponding minimum kinematic restitution coefficient on $\mu$. Apart from the frictionless case with $\mu=0.0$, both dependencies are exponential, 
\begin{eqnarray}
   \theta_{\mathrm{c}}  &=& a_{\theta}\mathrm{exp}(-b_{\theta}\mu)+c_{\theta},  \\
   e_{\mathrm{kin,min}} &=& a_{e}\mathrm{exp}(-b_{e}\mu)+c_{e},
\end{eqnarray}
where $a_{\theta} = 78.21\pm 2.6$, $b_{\theta} = 4.60\pm0.39$, $c_{\theta} = 10.56\pm2.10$, and $a_{e} = 0.23\pm0.02$, $b_{e} = 3.70\pm1.02$, $c_{e} = 0.67\pm0.02$. The presence of a finite $c$ implies that even in the case of infinite friction, where the kinematics should be entirely dominated by rolling, there must still be a sliding-dominated impact angle regime at near parallel impacts.

\subsubsection{Impact of an initially rotating disc}
\begin{figure}[h]
 \centering
 \includegraphics[width=\columnwidth]{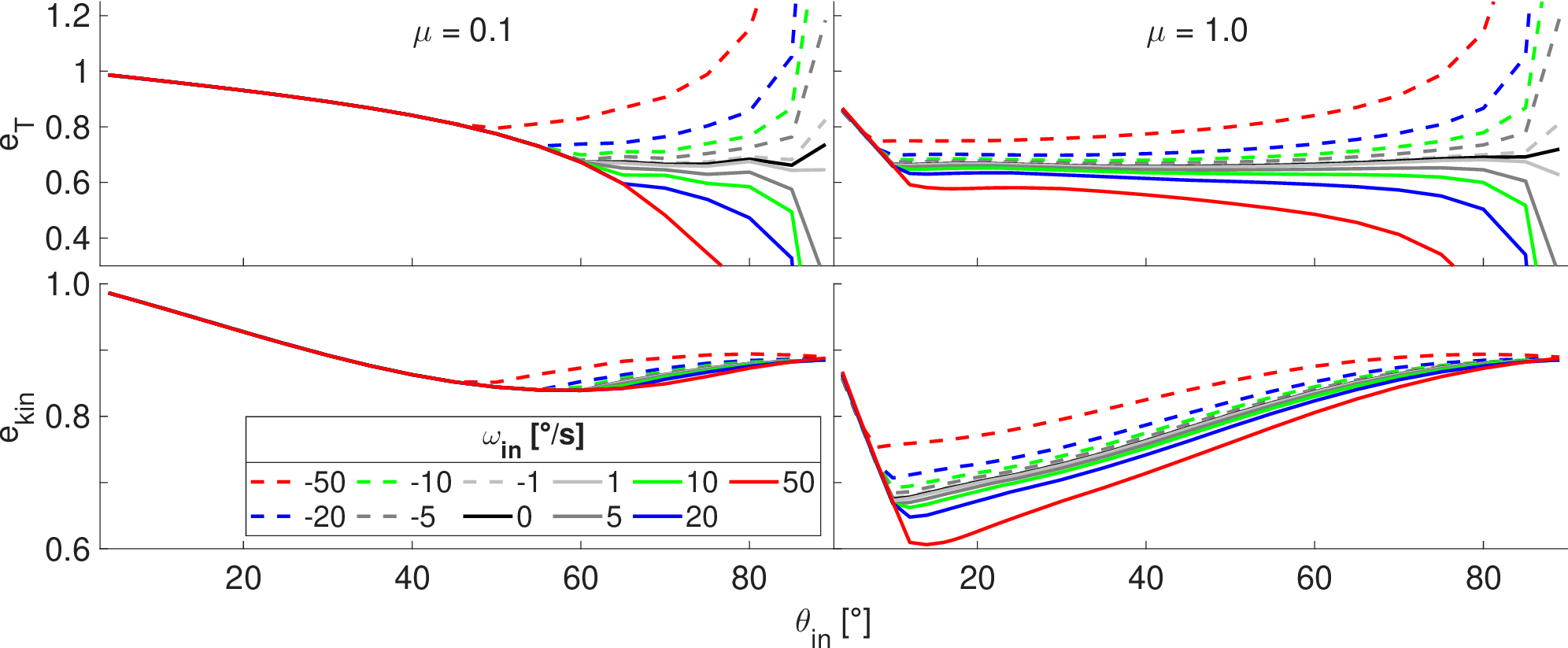}
 \caption{Influence of initial angular velocity $\omega_{\mathrm{in}} \in [-50,+50]^\circ/s$ on $e_{\mathrm{T}}$ (above) and $e_{\mathrm{kin}}$ (below) for $\mu=0.1$ (left) and $\mu=1.0$ (right).}
 \label{fig:N120_eTekin_omega}
\end{figure}

While for theory and simulation, the cases without inbound rotation $\omega_{\mathrm{in}}$ dominate in the literature, for many practical setups there will almost always be a finite $\omega_{\mathrm{in}}$ upon impact. As Fig.\,\ref{fig:N120_eTekin_omega} shows, any $\omega_{\mathrm{in}}$ can significantly alter the restitution coefficients. 

Rotation modifies in particular the tangential sliding velocity at the contact point,
\begin{equation}
 v_{c,T} = v_{T}-r\omega_{\mathrm{in}},
 \label{eq:v_tan_omega}
\end{equation}
with the centre-of-mass tangential velocity $v_{T}$. 
The additional contribution from rolling to $v_{c,T}$ therefore either amplifies the effect of friction on tangential restitution by reducing the effective tangential velocity if $\omega_{\mathrm{in}}>0$, or subdues it by increasing the effective tangential velocity if $\omega_{\mathrm{in}}<0$. The larger the impact angle is (i.e. the smaller the relative value of the tangential velocity component) the stronger is this effect. Consequently, this means that the overall functional dependence of $e_{\mathrm{T}}$ on $\theta$ can become non-monotonous when considering initial particle rotation, even if discounting the micro-slip oscillations in the rolling regime for $\omega_{\mathrm{in}}=0$. Friction does not fundamentally alter this behaviour.
Clockwise rotation ($\omega_{\mathrm{in}}<0$) will lead to an earlier occurrence of the rolling regime with larger restitution coefficients, counter-clockwise rotation ($\omega_{\mathrm{in}}<0$) will delay the rolling regime and result in lower coefficients. In the sliding regime tangential and kinematic restitution is unaffected by $\omega_{\mathrm{in}}$. For steep impacts, however, CCW rotation can lead to backwards deflection, with restitution coefficients $e_{\mathrm{T}}\ll 0$ for near normal impacts. The resulting deflection angle though is barely larger than 90$^{\circ}$ as shown previously in Fig.\,\ref{fig:N120_thetaout}, since the initial tangential velocity component itself is small. Likewise, CW rotation leads to $e_{\mathrm{T}}\gg 1$ for angular velocities as low as $\omega_{\mathrm{in}}=-5^{\circ}/s$, propelling the disc forward and leading to rebound angles less than $\theta_{\mathrm{in}}$. Due to the small initial tangential velocity the tangential restitution coefficients at near normal impacts are large, in our case we recorded coefficients $\sim -5$ and $\sim +4$ for $\mu=0.1$, $\theta_{\mathrm{in}}=89^{\circ}$, and $\omega_{\mathrm{in}}=\pm50^{\circ}/s$. The increase in $e_{\mathrm{T}}$ is slow at first but strong after $\theta_{\mathrm{in}}\approx 70^{\circ}$, with the onset of rapid increase apparently independent of $\mu$, but the maximal values tend to be larger for lower $\mu$.

The effect of inbound rotation on the kinematic restitution coefficient is less dramatic. CW and CCW rotation slightly decrease or increase $e_{\mathrm{kin}}$ in the rolling regime, but the coefficient converges against the same value for $\theta\rightarrow90^{\circ}$ for all $\omega_{\mathrm{in}}$. The effect is slightly stronger for large $\mu$, varying by about $\pm 0.1$ ($\approx 12\%$) for $\mu=1.0$ near the transition point, but likewise diminishes as $\theta_{\mathrm{in}}$ increases.

\begin{figure}[h]
 \centering
 \includegraphics[width=\columnwidth]{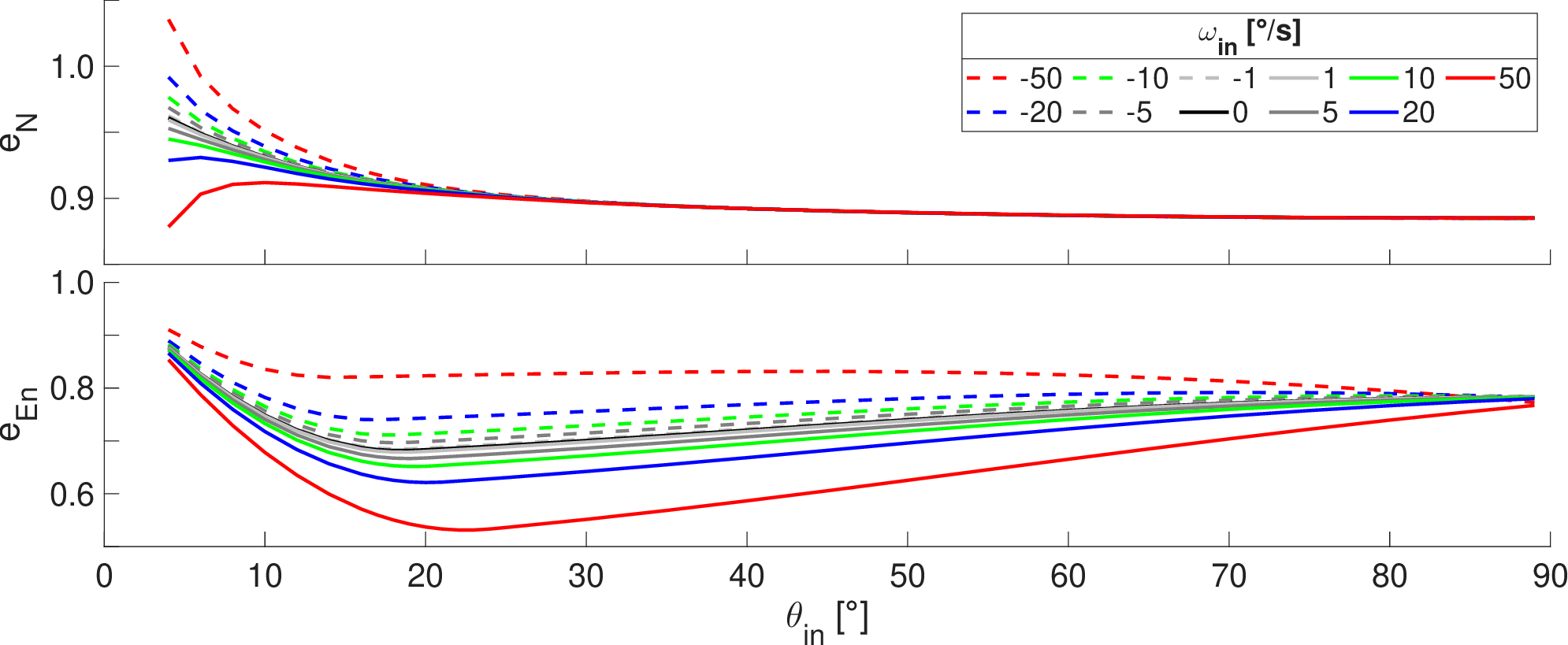}
 \caption{Variation of the normal- and energy coefficient of restitution $e_{\mathrm{N}}$, respective $e_{\mathrm{En}}$, with impact angle $\theta_{\mathrm{in}}$ and incoming angular velocity $\omega_{\mathrm{in}}$ for $\mu=0.5$. Different linestyles mark different values of $\omega_{\mathrm{in}}$, solid lines indicate $\omega_{\mathrm{in}}>0$ (i.e. CCW rotation) and dashed lines $\omega_{\mathrm{in}}<0$ (CW rotation).}
 \label{fig:N120_eNeEn_omega}
\end{figure}

The normal coefficient of restitution $e_{\mathrm{N}}$ in Fig.\,\ref{fig:N120_eNeEn_omega} is largely independent of $\omega_{\mathrm{in}}$, but as with $\mu$ shows some dependence on inbound rotation for $\theta\lesssim25^{\circ}$, approximately the same impact angle range in which $\mu$ was affecting $e_{\mathrm{N}}$. With increasing CW rotation $e_{\mathrm{N}}$ can rise to values larger than 1 for $\theta_{\mathrm{in}}\rightarrow 0$ due to energy transfer from the rotational into rectilinear degrees of freedom, although the practical effect is small. Likewise, CCW rotation decreases $e_{\mathrm{N}}$, possibly leading to a maximum at small, but non-zero impact angles.

The energy coefficient of restitution $e_{\mathrm{En}}$ as a measure of the total energy loss of during the collision largely follows the same trends as the kinematic restitution coefficient $e_{\mathrm{kin}}$: A brief, but strong decrease to a local minimum at low impact angles, followed by a slow increase until $\theta_{\mathrm{in}}=90^{\circ}$. For perfectly parallel and perfectly normal impacts, $e_{\mathrm{En}}$ is independent of the inbound angular velocity. For $0<\theta_{\mathrm{in}}<90^{\circ}$, CW rotation ($\omega_{\mathrm{in}}<0$) shifts the curve upwards to larger $e_{\mathrm{En}}$ with an earlier minimum, CCW rotation shifts it downwards and delays the minimum. For sufficiently strong CW rotation ($\omega_{\mathrm{in}}\gtrsim20^{\circ}/s$), additionally a secondary maximum in the restitution coefficient can appear after the minimum, closer to the final convergence at lower $|\omega_{\mathrm{in}}|$ and earlier for larger magnitudes.

\subsubsection{Impact of a rotating square}
\begin{figure}[b!]
 \centering
 \includegraphics[width=\columnwidth]{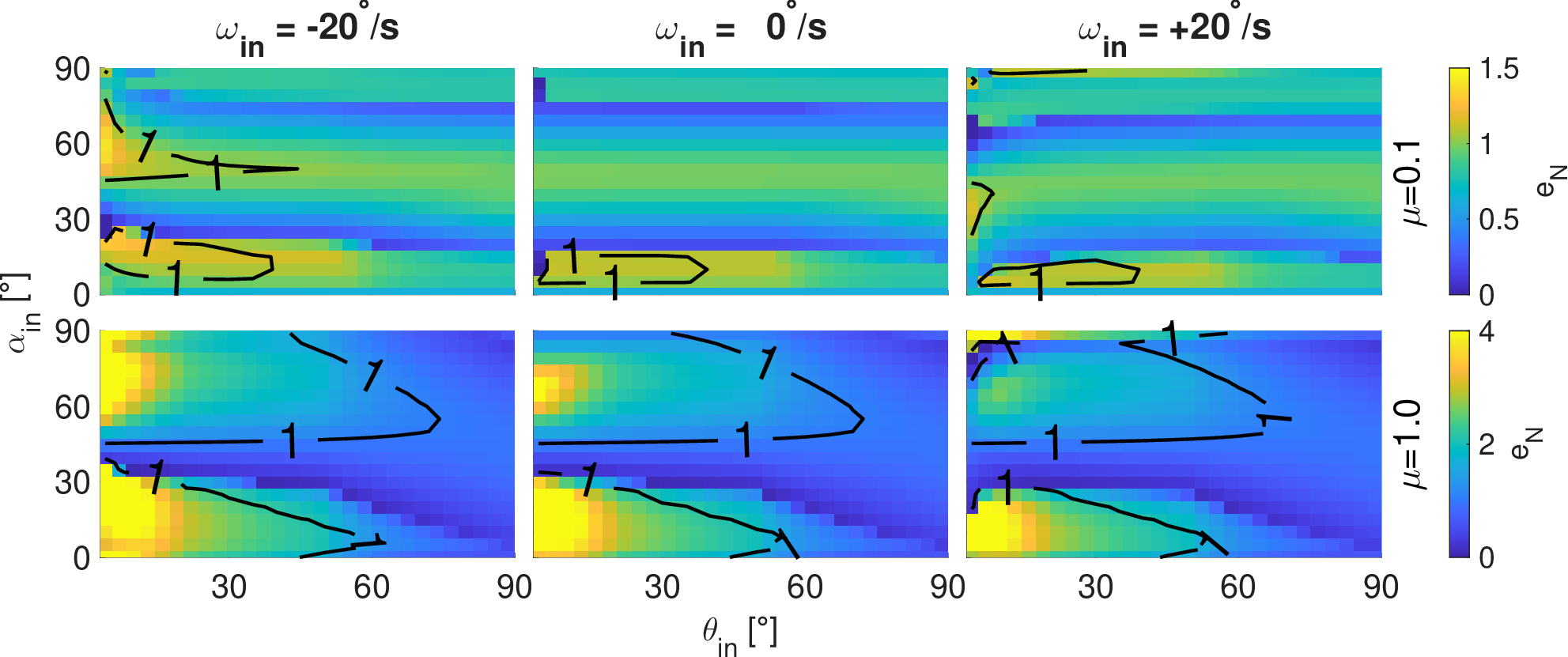}

 \includegraphics[width=\columnwidth]{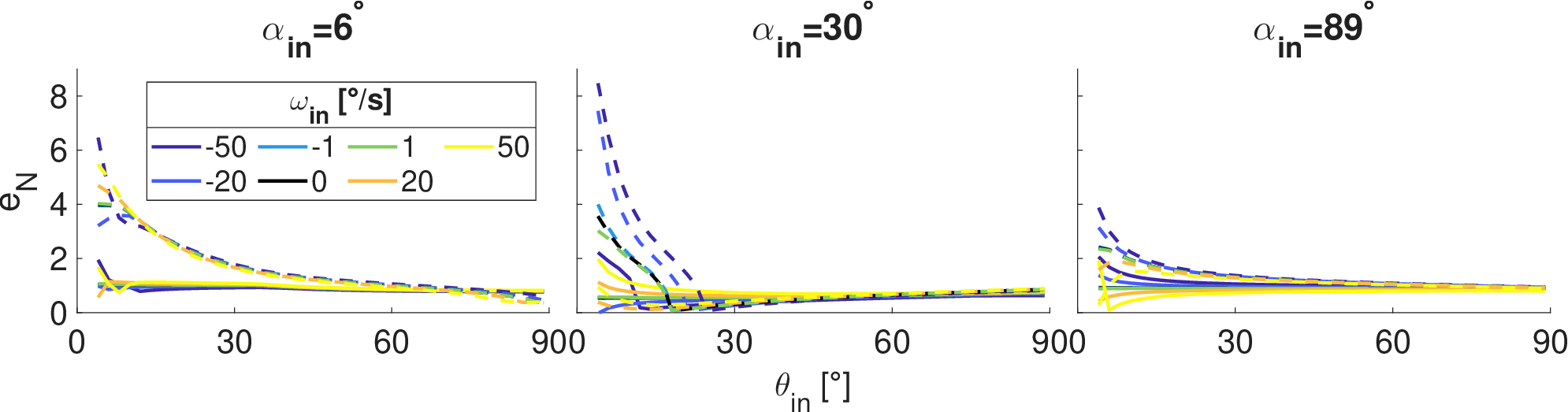}

 \includegraphics[width=\columnwidth]{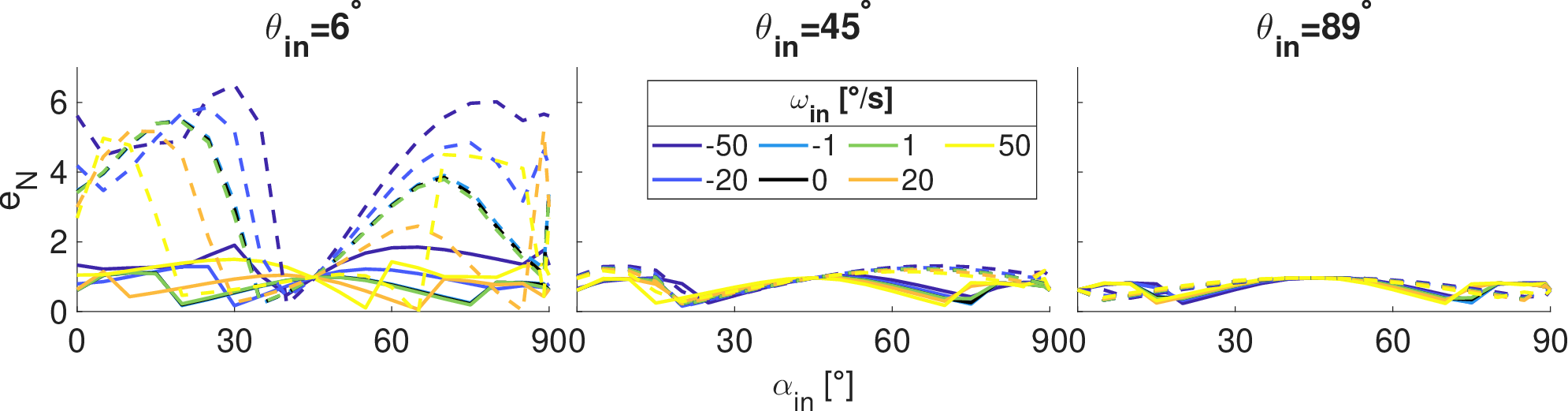}
\caption{Normal restitution coefficients $e_{\mathrm{N}}$ for the square particle.  The lines mark areas with $e_{\mathrm{N}}\geq1$. To improve readability, all colour ranges are limited to values below their maximum extent. The lower plots gives slices through the ($\theta_{\mathrm{in}},\alpha_{\mathrm{in}}$) maps for fixed $\alpha_{\mathrm{in}}$, respective $\theta_{\mathrm{in}}$. Solid lines denote $\mu=0.1$, the dashed lines $\mu=1.0$.}
 \label{fig:N004_eN_map}
\end{figure}

For the square particle, the normal coefficient of restitution, $e_{\mathrm{N}}$, depends more on the coefficient of friction than on the inbound angular velocity, see Fig.\,\ref{fig:N004_eN_map}. 
At low $\mu$ $e_{\mathrm{N}}$ is largely independent of the impact orientation $\theta_{\mathrm{in}}$ and stratifies according the impact orientation $\alpha_{\mathrm{in}}$. With increasing $\alpha_{\mathrm{in}}$ first increases to a maximum at around $\alpha_{\mathrm{in}}\approx 10^{\circ}$, followed by a decrease to a local minimum at $\alpha_{\mathrm{in}}\approx30^{\circ}$, a second maximum at $\alpha_{\mathrm{in}}\approx50^{\circ}$ and a second minimum at $\alpha_{\mathrm{in}}\approx80^{\circ}$. For $\theta_{\mathrm{in}}\rightarrow90^{\circ}$ large values of $e_{\mathrm{N}}$ decrease, low values increase. For forward facing particles ($\alpha_{\mathrm{in}}<45^{\circ}$) $e_{\mathrm{N}}>1$ is possible at shallow impact angles. Counter-clockwise rotation ($\omega_{\mathrm{in}}>0$) leaves the banded pattern unaffected at $\theta_{\mathrm{in}}\gtrsim25^{\circ}$, but distorts the bands to lower $\alpha_{\mathrm{in}}$ for shallow impacts. Coefficients greater than one become possible for the second maximum at around $\alpha_{\mathrm{in}}\approx45^{\circ}$. Conversely, for clockwise rotation ($\omega_{\mathrm{in}}<0$) the pattern is distorted towards larger $\alpha_{\mathrm{in}}$. For equal $|\omega_{\mathrm{in}}|$ CW rotation leads to both more frequent occurrence of $e_{\mathrm{N}}>1$ and larger values.

For large $\mu$ the banded pattern disappears and the combined $(\theta_{\mathrm{in}}, \alpha_{\mathrm{in}})$ dependence becomes more complicated. Two large zones of $e_{\mathrm{N}}>1$ appear for both forward and backward facing particles, extending up to $\theta_{\mathrm{in}}\approx 60^{\circ}$. For backward tilted particles the zone extends further, but the magnitude of $e_{\mathrm{N}}$ is comparatively smaller. In between these two zones an area of very low $e_{\mathrm{N}}$ occurs, following the upper boundary of the forward-facing-particle zone. Towards $\theta_{\mathrm{in}}\rightarrow 0^{\circ}$, the $e_{\mathrm{N}}$-zones again distort to lower or higher values of $\alpha_{\mathrm{in}}$ with the direction of inbound rotation, while the magnitude of $e_{\mathrm{N}}$ generally decreases with increasing angular velocity. For shallow impacts, $e_{\mathrm{N}}\leq1$ only occurs for vertex--centre-of-mass aligned particles, with CCW-rotation slightly increasing the window of occurrence for $e_{\mathrm{N}}\leq1$.

\begin{figure}[t!]
 \centering
 \includegraphics[width=\columnwidth]{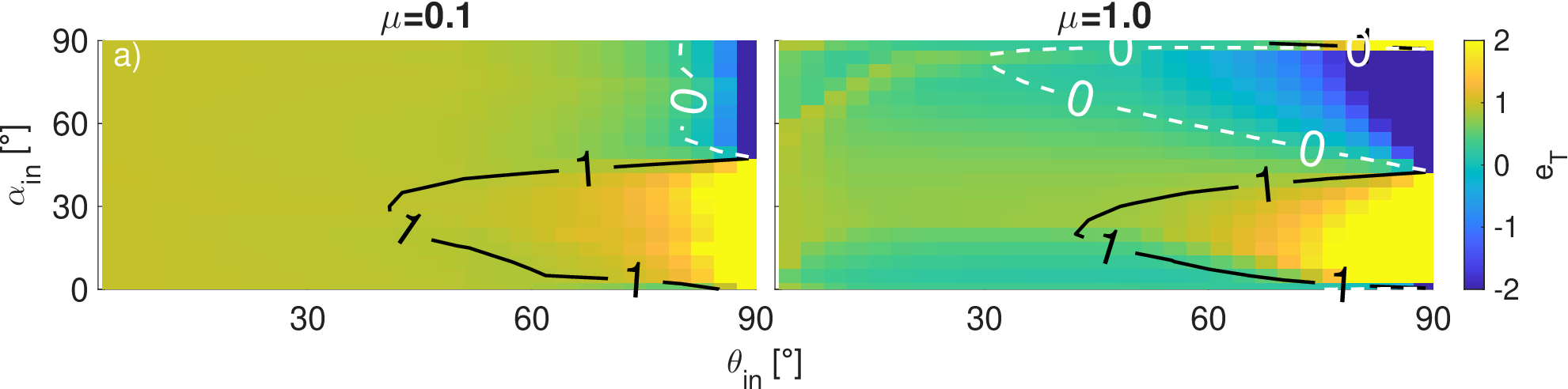}

 \includegraphics[width=0.6\columnwidth]{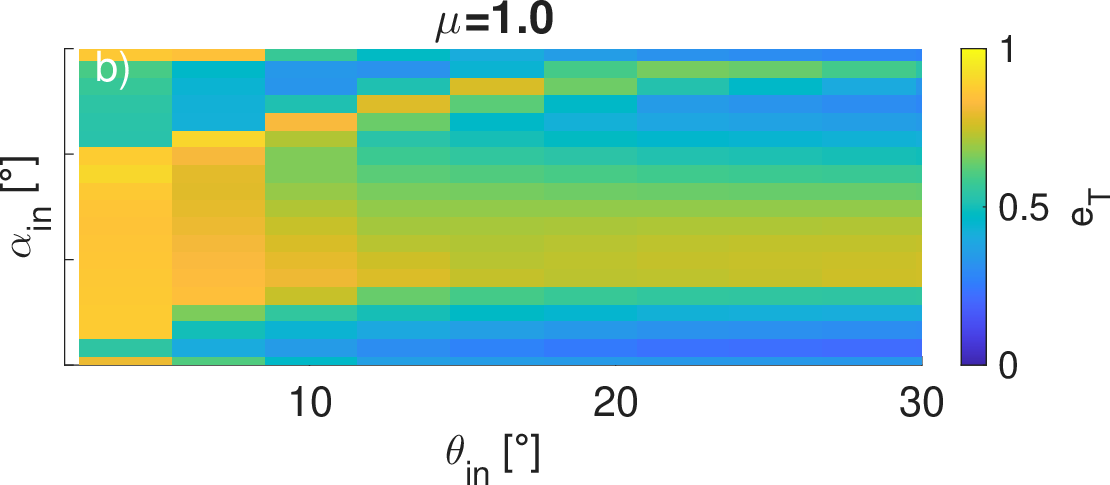}

 \includegraphics[width=\columnwidth]{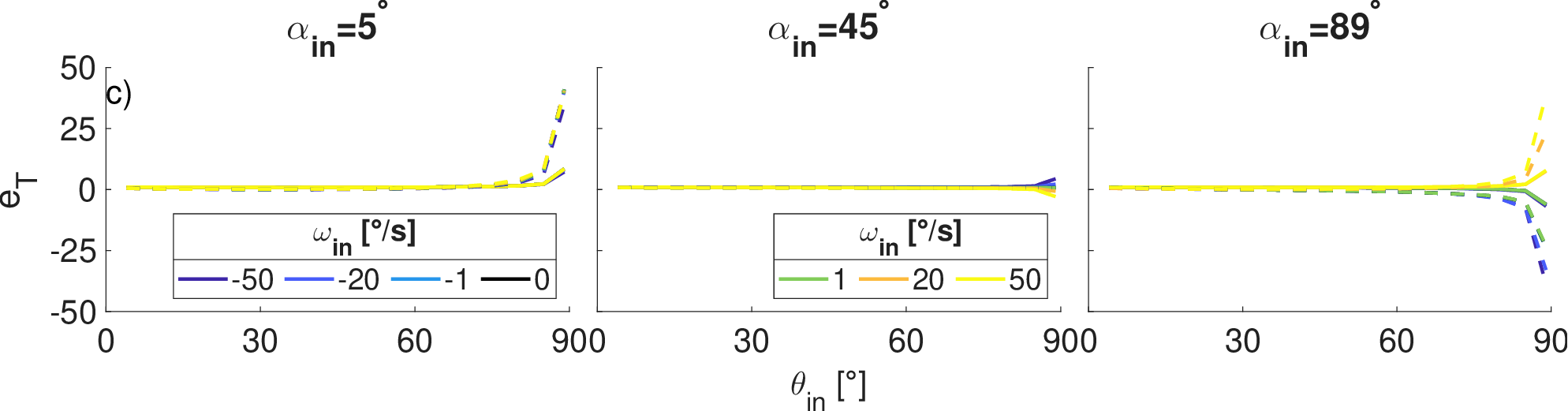}

 \includegraphics[width=\columnwidth]{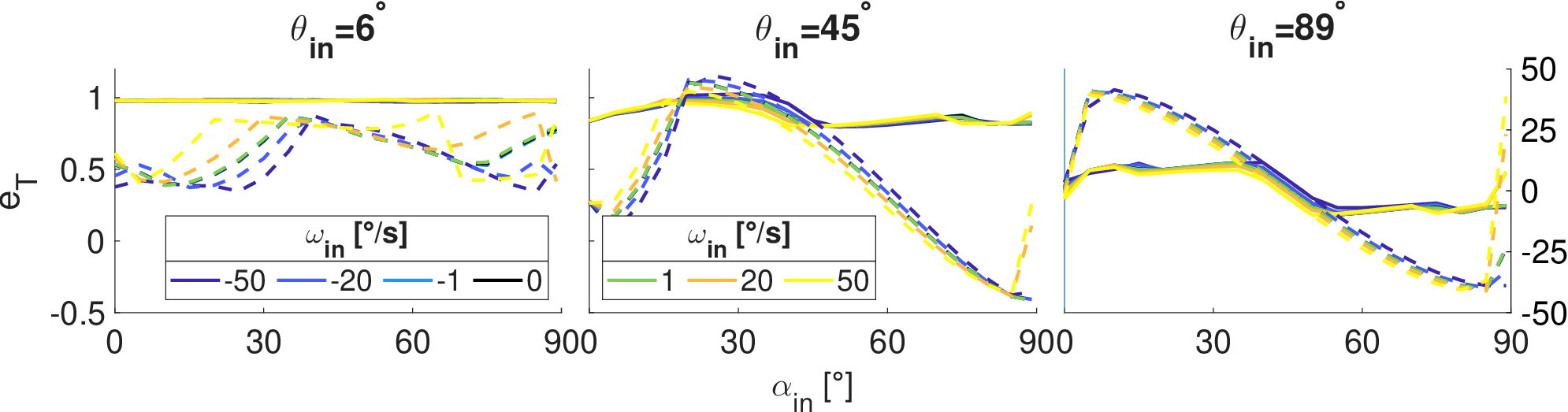}
 \caption{a) Tangential restitution coefficients $e_{\mathrm{T}}$ for the square particle for $\omega_{\mathrm{in}}=0$. We only show the data for $\omega_{\mathrm{in}}=0$, the influence of the rotation is too small to make a meaningful visual difference. To improve readability, all colour ranges are limited to values below their maximum extent. \\
b) Section of the $e_{\mathrm{T}}$ map for $\mu=1.0$, limited to $\theta_{\mathrm{in}}\leq30^{\circ}$ to show the variation in $0\leq e_{\mathrm{T}}\leq 1$.\\
c) Slices through the ($\theta_{\mathrm{in}},\alpha_{\mathrm{in}}$) maps for fixed $\alpha_{\mathrm{in}}$, respective $\theta_{\mathrm{in}}$. Solid lines show $\mu=0.1$, the dashed lines $\mu=1.0$.}
 \label{fig:N004_eT_map}
\end{figure}

The tangential restitution coefficient $e_{\mathrm{T}}$ in Fig.\,\ref{fig:N004_eT_map} likewise shows little dependence on $\omega_{\mathrm{in}}$ and is primarily affected by the friction coefficient. 
Whereas $e_{\mathrm{N}}$ mainly varies at shallow impact angles, $e_{\mathrm{T}}$ varies for steep impacts. Independent of $\mu$ and $\omega_{\mathrm{in}}$ forward facing particle orientation leads to $e_{\mathrm{T}}>1$ and backwards particle orientation leads to $e_{\mathrm{T}}<0$. 
As with the disc, the magnitude of $e_{\mathrm{T}}$ grows rapidly as the impact becomes normal (Fig.\,\ref{fig:N004_eT_map}, a). For our testing parameter range we recorded $e_{\mathrm{T}}=\pm41$. However, unlike the disc, inbound rotation is not needed to reach large $|e_{\mathrm{T}}|$, orientation alone is already sufficient.
 Outside the domains with $e_{\mathrm{T}}<0$ and $e_{\mathrm{T}}>1$, the variation in $e_{\mathrm{T}}$ is depends on $\mu$. If $\mu$ is small, then then $e_{\mathrm{T}}$ is largely constant at $e_{\mathrm{T}}\approx 0.94$. 
If, on the other hand, $\mu$ is large, then the dependence on $\theta_{\mathrm{in}}$ and $\alpha_{\mathrm{in}}$ is more complex. Three $e_{\mathrm{T}}\gtrsim0$ domains exist: For forward facing particle orientation at all impact angles, and for forward facing particle orientation at the same $\theta_{\mathrm{in}}$-range, but split by a small boundary of $e_{\mathrm{T}}\lesssim1$.
The initial angular velocity $\omega_{\mathrm{in}}$ only notably affects $e_{\mathrm{T}}$ for near normal impacts (Fig.\,\ref{fig:N004_eT_map}, c), when the particle is either slightly forwards or backwards tilting.
Forward tilt will always lead to $e_{\mathrm{T}}\gg 1$ for all $\omega_{\mathrm{in}}$, while backwards orientation will have $e_{\mathrm{T}}\gg 1$ only for $\omega_{\mathrm{in}}\geq+20^{\circ}/s$, while $\omega_{\mathrm{in}}\leq-20^{\circ}/s$ leads to $e_{\mathrm{T}}\ll -1$.
For shallow impact angles and larger $\mu=1.0$, $\omega_{\mathrm{in}}$ also shifts the $\alpha_{\mathrm{in}}$-range in which $e_{\mathrm{T}}$ oscillates, for moderate or large impact angles, this effect does not occur.

\section{Implications for numerical simulations}
Many simulations introduce a number of simplifications to improve their performance. In particular common are: I) basing the interactions on single fixed values of the different restitution coefficients as a stand-in for various dissipative material parameters (or at least derive their material parameters in some form from the restitution coefficients), assuming the various dependencies to be negligibly small. II) simplify their particles as spheres, where some sort of rolling friction then acts as a proxy for the actual particle shape.

For frictionless hard-sphere systems, the use of restitution coefficients may be acceptable: Interaction occurs only in the normal direction and the angular degrees of freedom are decoupled from the rectilinear motion. The velocity dependence of $e_{\mathrm{N}}$ can easily be taken into account for any force model, and the contact direction dependence is small enough to probably be negligible in most cases.

However, real materials are always frictional and so tangential interaction must be included. Taking a fixed value of $e_{\mathrm{T}}$ only describes a contact situation that is not even unique, even for a round particle, much less a specific material. As shown above in Sec.\,\ref{sec:res_restitution}, the same value of $e_{\mathrm{T}}$ can be mapped onto a wide variety of $(\omega_{\mathrm{in}}, \theta, \mu)$-combinations and so is highly situational at best. Even for the same impact conditions, varying the impact direction alone can lead to a significant change in tangential restitution\,\cite{DomenechCarbo2024} (e.g. a decrease of about 30\% for our simulation parameters).

Deriving a specific $e_{\mathrm{T}}$ from a prescribed unique $e_{\mathrm{N}}(\theta,\omega)$ may be conditionally possible, e. g. combining the approaches shown in\,\cite{Sondergaard1990} and\,\cite{Cross2019}. This, however, necessitates a case distinction, whether the impact angle is above or below a critical value, which itself is dependent on a complex combination of material parameters and impact conditions. The convenience of describing the impact with a unique scalar value is now lost. Further, the transition between the different branches of $e_{\mathrm{T}}(\theta)$ at the specific $\theta_{c}$ may not necessarily be smooth and thus may pose problems for the numerical integration.Lastly, assuming a constant value for $e_{T}$ in the rolling regime for impacts without inbound rotation also does not capture the undulations that arise from micro-slip at the contact surface\,\cite{Johnson1985,Stronge2000}), and so poses another source of error.

We can go further. If the use of restitution coefficients is already problematic for round particles, how well do they describe non-round particles, even if using a version specifically derived for non-spherical particles, such as\,\cite{Wedel2024} or\,\cite{Huang2022}? We have shown how the normal and the tangential restitution coefficients for a simple square particle depend on a complex, non-linear interplay of many parameters, from particle geometry and impact direction to material properties. These dependencies are not independent, so the coefficients cannot be decomposed into a linear-combination of individual effects. Instead, these parameters mutually influence each other. In addition, the transfer of energy between rotation and translation can easily produce large values of both the normal and tangential restitution coefficient without requiring external excitation, so that treating $1$ as an upper limit of the coefficients quickly loses its meaning.

This problem feeds back into the overall problem of modelling particle shape. When a disc (or sphere) detaches, the contact is over, and there will be no more interaction without an external influence. For aspherical particles this is not the case. The orientation-dependence of the contact distance is enough to allow detachment while the particles are still approaching each other, or induce multiple successive contacts after separation without the need for any external force. This is a purely geometrical effect and cannot be reproduced with round particles, no matter how the rotational degrees of freedom are constrained. The effect may be small, depending on the material, but just as well can lead to large changes in the post-contact kinematics compared to those of round particle. It may pose little issue in dense granular packings where the contacts remain intact throughout most of the simulation. For dilute systems or particle-wall systems (such as rockfall modelling), where contacts are constantly being made and broken, errors can accumulate and the overall problem will certainly be more severe. At the end, most granular particles are non-spherical, so accounting for shape is necessary to obtain the correct mechanical behaviour, whether it is through complex polytope approaches such as\,\cite{Matuttis2014} or clumped particle models (e.g.\,\cite{Jiang2026}).

\section{Conclusions}
In this work we have the planar impact of a initially rotating, frictional disc and square by means of a two-dimensional discrete element method. We have systematically varied the impact angle, inbound angular velocity and friction coefficient, and for the square the initial orientation as well. We have shown how the combination of parameters affects the post-collision kinematics of the particles and discussed the resulting coefficients of restitution. Our findings are consistent with our own prior simple experiments\,\cite{Krengel2024} and simulations\,\cite{Krengel2026}, as well as with field studies in the field of impact mechanics and rockfall mechanics made by other groups. Below we summarize the principal results of our work.

The rebound characteristics of the disc and the square resemble each other only if the centre of mass of the square is vertically aligned with its lowest vertex upon impact. For any other orientation of the square, the functional dependencies of the rebound kinematics are fundamentally different.

Inbound rotation barely affects the rebound angle for the disc but can significantly alter the deflection of the square, in particular for backward-tilted particles where the centre of mass trails the contact point. Friction amplifies the effect of inbound orientation in the square rebound.

The disc can bounce backward only at steep impact angles and with sufficiently strong inbound counter-clockwise rotation. The square can have any combination of forward or backward deflection with forward or backward angular velocity at rebound for a wide variety of inbound conditions.

Discs ever only have a single impact event without external influence. Square particles can have series of multiple consecutive impacts without any external influence which can significantly alter the rebound behaviour before final separation, purely due to orientation changes and induced angular velocity. This is due to hard, geometric constraints that cannot be overcome by any sort of modified force law. 

Inbound rotation significantly alters the restitution coefficients, in particular the tangential restitution coefficient, of both the disc and the square. For the square, the influence of particle orientation also leads to notable changes in the normal restitution coefficient, while transfer of energy between different different degrees of freedom easily allows coefficients above unity or below zero.

Our study was limited to moderate inbound angular, $|\omega_{\mathrm{in}}|\leq 50^{\circ}/s$. Larger rotation obviously can occur just as well. However, eventually the contribution of rotation to the tangential contact velocity will dominate over the rectilinear velocity, which significantly alters the dynamics of the impact, especially at steeper impact angles. A thorough discussion of this condition is beyond the scope of the current manuscript and will be discussed in a follow up work. The influence of particle shape will also change in three-dimensional settings. The additional degrees of freedom for the particle motion and orientation will lead to more complex rebound behaviour than possible in two dimensions, in particular scattering in directions tangential to the impact plane.

Overall, while various models of restitution coefficients can be derived to mimic non-spherical using a spherical element, the impact kinematics vary already at the geometry level which cannot be reproduced regardless of the constraints and conditions applied to a round particle. While this may be less of an issue in dense systems, for the general case the necessary conclusion is rather that one cannot have their shape and their computation be efficiently simple too.

\section*{Acknowledgements}
DK is grateful for the support by Professor Shun Nomura of Tokyo University of Marine Science and Technology and to Professor Hans-Georg Matuttis, Dr. Haoran Jiang and Dr. Jian Chen for many helpful comments during the writing of this manuscript.

\section*{Data availability}
Data is available from the corresponding author upon reasonable request.

\section*{CRediT authorship contribution statement}
\textbf{D. Krengel:} D.K. Writing – original draft, Writing – review \& editing, Visualization, Validation, Software,  Methodology, Investigation, Formal analysis, Data curation, Conceptualization

\section*{Ethics declaration}
The authors declare that they have no known competing financial interests or personal relationships that could have appeared to influence the work reported in this article.

\section*{Funding declaration}
No funding was received for this research.

\section*{AI usage}
Perplexity using GPT-6.2 was used to correct the introduction and section 4 for grammatical and interpunctuation mistakes and to highlight redundant formulations. Any textual changes were made by the author.

\appendix
\section*{Discs or high-order polygons}
\begin{figure}[t]
 \centering
 \includegraphics[width=0.7\columnwidth]{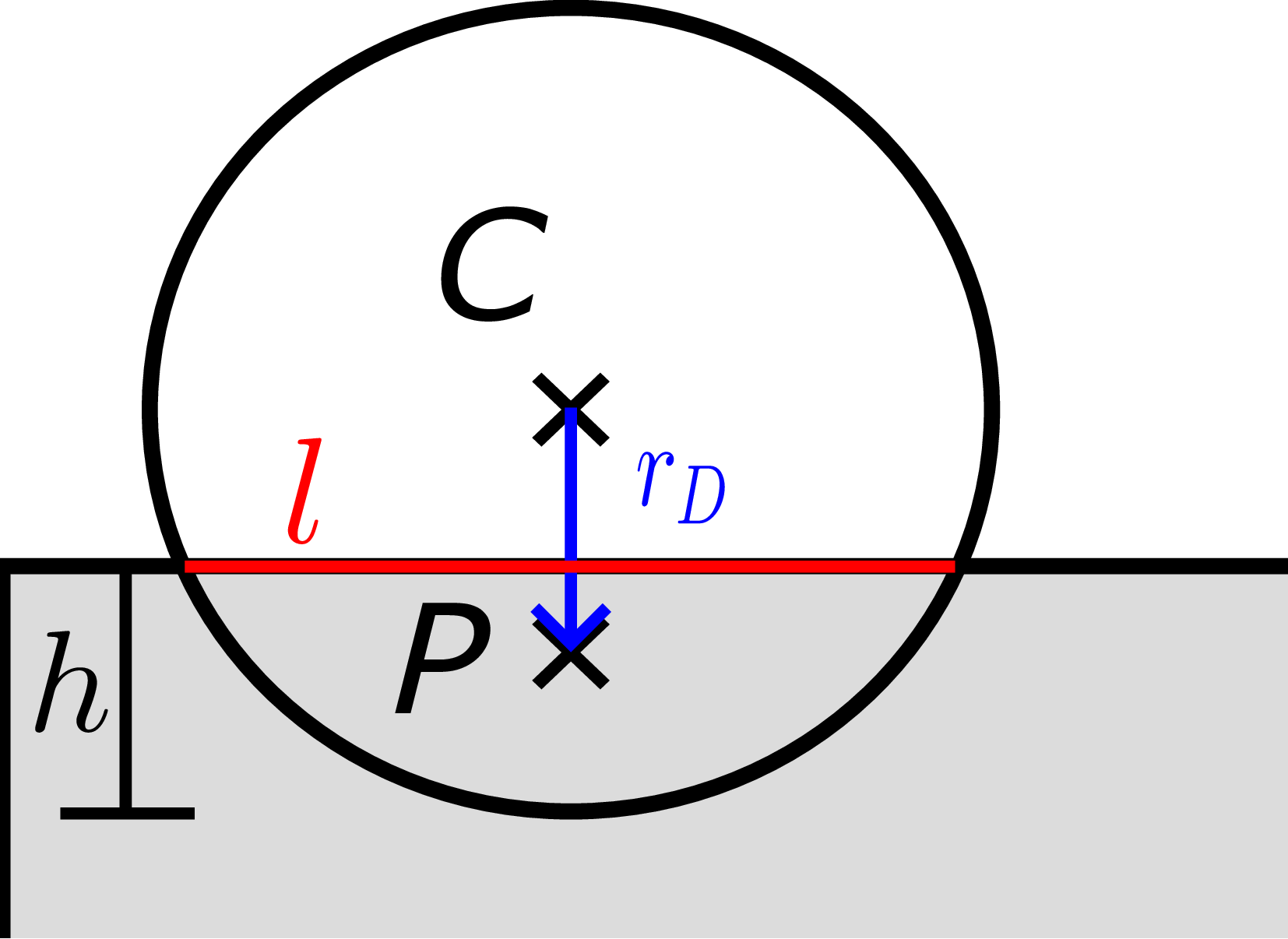}
 \caption{Contact geometry between the disc and the wall, with the overlap centroid $\bm{P}$, the contact vector $\mathbf{r}_{\mathrm{P}}$  and the contact length $l$. The contact normal and tangential directions are given by $\bm{n}$ and $\bm{t}$, the penetration depth of the disc by $h$. The overlap is significantly exaggerated for the purpose of illustration.}
 \label{fig:DEMmethod_disc}
\end{figure}

In the simulations discussed above we have utilized polygons with high corner numbers ($N_{\mathrm{C}}=120$, deviation in Wadell-roundness\,\cite{Wadell1932} from true discs $\sim 3.4\cdot 10^{-4}$\%) as a stand-in for discs. We briefly compare here the behaviour of the polygons with actual discs impacting on a horizontal plane. As the algorithm explained in sec.\,\ref{ssec:method} is devised for polygons, to adapt if for discs we replace the overlap area for polygons with a circle segment (Fig.\,\ref{fig:DEMmethod_disc}),
\begin{equation}
A=r^2\cdot\mathrm{arccos}\left(1-\frac{h}{r}\right)-(r-h)\sqrt{2rh-h^2},
\end{equation}
where $r$ is the radius of the disc and $h$ the penetration depth of the disc.
The forces act on the centroid $\mathbf{P}^(P_x,P_y)$ of the overlap area in distance $r_{\mathrm{D}}$ of $C$, given by
\begin{equation}
P_y=C_y-\frac{l^3}{12 A},
\end{equation}
where 
\begin{equation}
l=2\sqrt{2rh-h^2}
\end{equation}
is the length of the intersection line, and $P_x=C_x$ and $C_y$ are the centre of mass coordinates of the disc. This change allows us to adapt the same polygonal formalism for the interaction between a round particle and a flat wall, provided the interaction remains distant from the vertices of the wall.

\begin{figure}[t]
 \centering
 \includegraphics[width=\columnwidth]{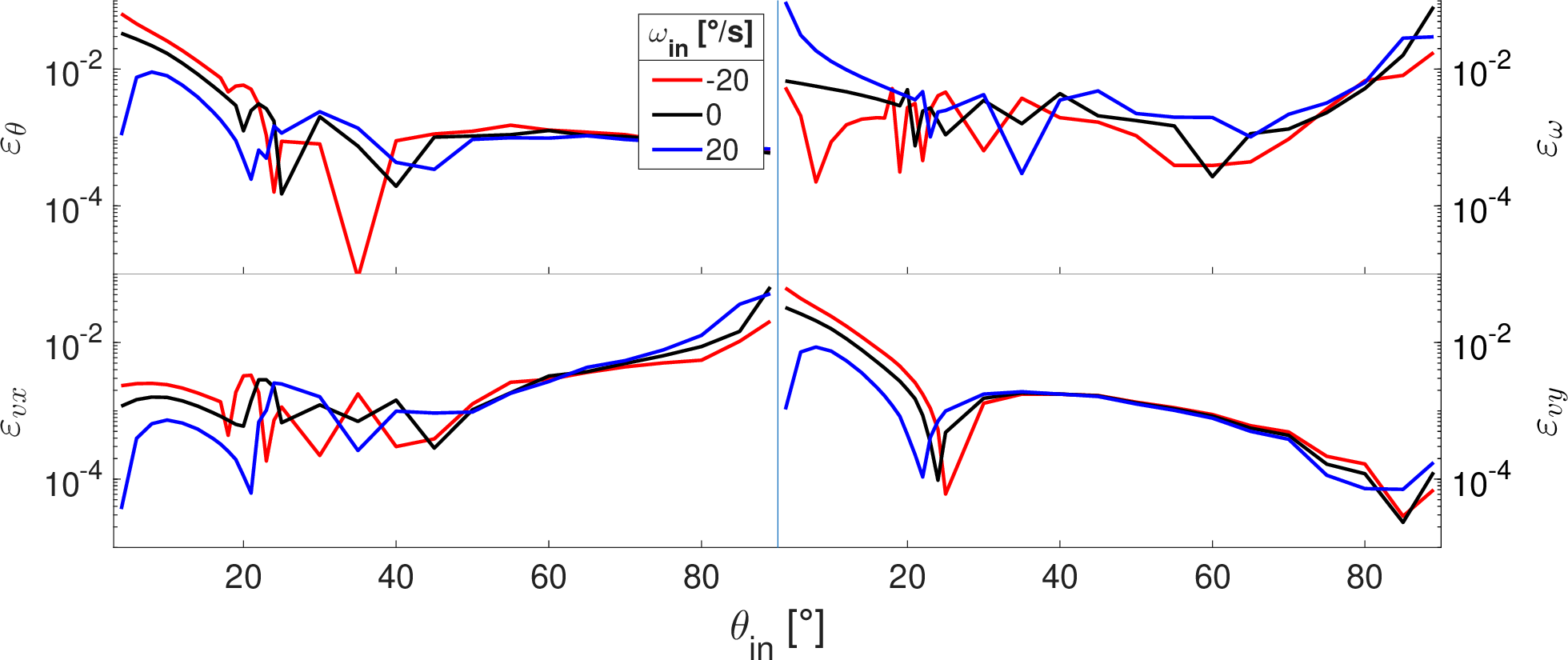}
 \caption{Relative deviation $\varepsilon$ in the rebound angle $\theta$, rebound angular velocity $\omega$, horizontal and vertical velocities $v_x$ and $v_y$.}
 \label{fig:discN120_comparison}
\end{figure}

In Fig.\,\ref{fig:discN120_comparison} we show the relative error
\begin{equation}
 \varepsilon = \left|\frac{\mathrm{Disc}-\mathrm{N120}}{\mathrm{N120}}\right|
\end{equation}
between the kinematics of a perfect disc and a regular polygon with 120 corners for the rebound angle $\theta_{\mathrm{out}}$, the rebound angular velocity $\omega_{\mathrm{out}}$, the horizontal rebound velocity $v_{x,\mathrm{ out}}$ and the vertical rebound velocity $v_{y,\mathrm{ out}}$. For all parameters, the relative error is less than 10\% and can drop to as low as $10^{-5}$\%. Typically, the error increases either towards parallel or perpendicular impact angles. Inbound rotation has no significant effect on the size of the error, nor does the error in anyway appear to depend on the value of $\omega_{\mathrm{in}}$.

\bibliography{impact_rotation}
\end{document}